\documentclass[manuscript,screen,nonacm]{acmart}
\acmJournal{TOMS}
\usepackage{booktabs}
\usepackage{url}
\makeatletter\g@addto@macro{\UrlBreaks}{\do\a\do\b\do\c\do\d\do\e\do\f\do\g\do\h\do\i\do\l\do\m\do\n\do\o\do\p\do\r\do\s\do\t\do\u\do\v\do\y}\makeatother
\usepackage{pgfplots}
\pgfplotsset{compat=1.17}
\usetikzlibrary{patterns}
\usepackage[capitalise]{cleveref}

\newcommand{\TOneWorst}{$1.4\times 10^{-14}$}
\newcommand{\TOneCount}{210}
\newcommand{\PkDfmaMed}{33.05}

\newcommand{\PkEndDmmaMed}{61.44}

\newcommand{\CopyLtwoLo}{8.97}
\newcommand{\CopyLtwoHi}{9.04}
\newcommand{\CopyHbmLo}{3.44}
\newcommand{\CopyHbmHi}{3.46}
\newcommand{\DmmaFiveAMed}{35.1}

\newcommand{\XpkFiveAMed}{1.06}

\newcommand{\XcubFiveAMed}{4.76}

\newcommand{\XownFiveAMed}{2.96}

\newcommand{\DmmaSixAMed}{31.3}

\newcommand{\XpkSixAMed}{0.95}

\newcommand{\XcubSixAMed}{3.57}

\newcommand{\XownSixAMed}{2.76}

\newcommand{\DmmaFiveBMed}{36.9}

\newcommand{\XpkFiveBMed}{1.12}

\newcommand{\XcubFiveBMed}{4.69}

\newcommand{\XownFiveBMed}{3.01}

\newcommand{\DmmaSixBMed}{31.9}

\newcommand{\XpkSixBMed}{0.97}

\newcommand{\XcubSixBMed}{3.29}

\newcommand{\XownSixBMed}{2.72}

\newcommand{\DmmaFiveCMed}{40.8}

\newcommand{\XpkFiveCMed}{1.23}

\newcommand{\XcubFiveCMed}{3.85}

\newcommand{\XownFiveCMed}{3.14}

\newcommand{\DmmaSixCMed}{34.5}

\newcommand{\XpkSixCMed}{1.05}

\newcommand{\XcubSixCMed}{2.89}

\newcommand{\XownSixCMed}{2.78}

\newcommand{\DmmaFiveDMed}{39.1}

\newcommand{\XpkFiveDMed}{1.18}

\newcommand{\XcubFiveDMed}{4.39}

\newcommand{\XownFiveDMed}{2.95}

\newcommand{\DmmaSixDMed}{31.3}

\newcommand{\XpkSixDMed}{0.95}

\newcommand{\XcubSixDMed}{3.15}

\newcommand{\XownSixDMed}{2.57}

\newcommand{\DmmaFiveEMed}{41.7}

\newcommand{\XpkFiveEMed}{1.26}

\newcommand{\XcubFiveEMed}{4.35}

\newcommand{\XownFiveEMed}{2.88}

\newcommand{\DmmaSixEMed}{34.5}

\newcommand{\XpkSixEMed}{1.05}

\newcommand{\XcubSixEMed}{3.18}

\newcommand{\XownSixEMed}{2.58}

\newcommand{\DmmaFiveFMed}{41.0}

\newcommand{\XpkFiveFMed}{1.24}

\newcommand{\XcubFiveFMed}{2.69}

\newcommand{\XownFiveFMed}{2.74}

\newcommand{\DmmaSixFMed}{36.9}

\newcommand{\XpkSixFMed}{1.12}

\newcommand{\XcubSixFMed}{2.14}

\newcommand{\XownSixFMed}{2.56}

\newcommand{\DmmaFiveGMed}{35.4}

\newcommand{\XpkFiveGMed}{1.07}

\newcommand{\XcubFiveGMed}{2.18}

\newcommand{\XownFiveGMed}{2.39}

\newcommand{\DmmaSixGMed}{32.4}

\newcommand{\XpkSixGMed}{0.98}

\newcommand{\XcubSixGMed}{1.73}

\newcommand{\XownSixGMed}{2.27}

\newcommand{\XpkFiveLo}{1.05}
\newcommand{\XpkFiveHi}{1.31}
\newcommand{\XcubFiveLo}{2.10}
\newcommand{\XcubFiveHi}{4.85}
\newcommand{\XownFiveLo}{2.38}
\newcommand{\XownFiveHi}{3.17}
\newcommand{\BoneFiveLo}{0.35}
\newcommand{\BoneFiveHi}{0.46}
\newcommand{\CubWinFiveLo}{34}
\newcommand{\CubWinFiveHi}{206}
\newcommand{\DmmaWinFiveLo}{304}

\newcommand{\XpkSixLo}{0.94}
\newcommand{\XpkSixHi}{1.12}
\newcommand{\XcubSixLo}{1.72}

\newcommand{\XownSixLo}{2.27}

\newcommand{\CubWinSixLo}{233}
\newcommand{\CubWinSixHi}{1443}

\newcommand{\DmmaWinSixHi}{1401}

\newcommand{\RetLo}{0.79}
\newcommand{\RetHi}{0.93}

\newcommand{\PowSixHi}{592}

\newcommand{\XpkFiveMidLo}{1.17}
\newcommand{\XpkFiveMidHi}{1.31}

\newcommand{\PbClkFiveLo}{1573}
\newcommand{\PbClkFiveHi}{1841}
\newcommand{\PbClkSixLo}{1316}
\newcommand{\PbClkSixHi}{1681}
\newcommand{\PbPcRetLo}{0.96}
\newcommand{\PbPcRetHi}{1.02}
\newcommand{\PbPcRetDLo}{0.96}

\newcommand{\PbInRunLo}{0.96}
\newcommand{\PbInRunHi}{1.03}
\newcommand{\PbSmiLowLo}{5.5}
\newcommand{\PbSmiLowHi}{7.4}
\newcommand{\PbQoneLo}{0.040}
\newcommand{\PbQoneHi}{0.055}

\newcommand{\PbPredIn}{55, 125, 173}
\newcommand{\PbPredBelow}{64, 81, 85}
\newcommand{\PbPredBelowBy}{0.13}
\newcommand{\PbPredAbove}{48}

\newcommand{\SusOverBurstC}{0.87}

\newcommand{\SusOverBurstD}{0.88}

\newcommand{\SusOverBurstE}{0.85}

\newcommand{\BurstXpkLo}{1.06}
\newcommand{\BurstXpkHi}{1.52}

\newcommand{\BurstBoneLo}{0.30}
\newcommand{\BurstBoneHi}{0.45}
\newcommand{\BurstSusOverBurstLo}{0.85}
\newcommand{\BurstSusOverBurstHi}{0.99}

\newcommand{\BurstXpkMidLo}{1.33}
\newcommand{\BurstXpkMidHi}{1.52}

\newcommand{\BurstLoopMsMidLo}{16}
\newcommand{\BurstLoopMsMidHi}{27}
\newcommand{\PhCtwoa}{1.05}

\newcommand{\PhCtwobC}{1.21}
\newcommand{\PhCtwobD}{1.17}

\newcommand{\PhCthree}{2.10}
\newcommand{\PhCfourTwo}{2.61}

\newcommand{\SusMinTf}{34.7}
\newcommand{\SusMinTfK}{173}

\newcommand{\NcuLdgWfLo}{16.1}
\newcommand{\NcuLdgWfHi}{17.0}
\newcommand{\NcuLdsWfLo}{1.7}
\newcommand{\NcuLdsWfHi}{1.9}
\newcommand{\NcuDfmaLoneLo}{77}
\newcommand{\NcuDfmaLoneHi}{97}
\newcommand{\NcuDfmaFpLo}{30}
\newcommand{\NcuDfmaFpHi}{50}
\newcommand{\NcuLdgSecLo}{4.3}
\newcommand{\NcuLdgSecHi}{4.9}

\newcommand{\NcuSixTensorLo}{59}
\newcommand{\NcuSixTensorHi}{86}

\newcommand{\NcuDfmasLoneLo}{34}
\newcommand{\NcuDfmasLoneHi}{40}
\newcommand{\NcuDfmasFpLo}{37}
\newcommand{\NcuDfmasFpHi}{49}

\newcommand{\EthirteenCublas}{11.94}
\newcommand{\EthirteenPeak}{62.71}
\newcommand{\CubEffFiveD}{11.0}
\newcommand{\CubHaloFive}{1.234}

\newcommand{\CubHaloSix}{1.121}
\newcommand{\PilotShortC}{46.2}
\newcommand{\PilotShortWinC}{17}
\newcommand{\DeriveOK}{all seven}
\newcommand{\NbA}{36}
\newcommand{\NbB}{49}
\newcommand{\NbC}{64}
\newcommand{\NbD}{121}
\newcommand{\NbE}{121}
\newcommand{\NbF}{64}
\newcommand{\NbG}{22}
\newcommand{\FitBzero}{19}
\newcommand{\FitEinf}{0.89}
\newcommand{\WaveEff}{0.97}
\newcommand{\CapPredA}{0.57}
\newcommand{\CapMeasA}{0.57}

\newcommand{\CapPredB}{0.63}
\newcommand{\CapMeasB}{0.62}

\newcommand{\CapPredC}{0.67}
\newcommand{\CapMeasC}{0.66}

\newcommand{\CapPredD}{0.75}
\newcommand{\CapMeasD}{0.75}

\newcommand{\CapPredE}{0.75}
\newcommand{\CapMeasE}{0.73}

\newcommand{\CapPredF}{0.67}
\newcommand{\CapMeasF}{0.69}

\newcommand{\CapPredG}{0.47}
\newcommand{\CapMeasG}{0.60}

\newcommand{\HeldWithin}{4}

\newcommand{\StallLsA}{5.2}
\newcommand{\StallBarA}{2.7}

\newcommand{\StallLsB}{7.4}
\newcommand{\StallBarB}{2.6}

\newcommand{\StallLsC}{3.6}
\newcommand{\StallBarC}{1.4}

\newcommand{\StallLsD}{0.9}
\newcommand{\StallBarD}{0.8}
\newcommand{\StallMathD}{12.3}
\newcommand{\StallLsF}{3.0}
\newcommand{\StallBarF}{1.2}

\newcommand{\StallLsG}{2.3}
\newcommand{\StallBarG}{1.8}

\newcommand{\TrafModelOA}{7.3}
\newcommand{\TrafPilotOA}{5.0}
\newcommand{\TrafModelPA}{0.83}

\newcommand{\TrafModelOB}{8.5}
\newcommand{\TrafPilotOB}{7.2}
\newcommand{\TrafModelPB}{0.98}

\newcommand{\TrafModelOC}{9.7}
\newcommand{\TrafPilotOC}{11.7}
\newcommand{\TrafModelPC}{1.12}

\newcommand{\TrafModelOD}{33.3}
\newcommand{\TrafPilotOD}{24.9}
\newcommand{\TrafModelPD}{1.57}

\newcommand{\TrafModelOF}{19.1}
\newcommand{\TrafPilotOF}{25.6}
\newcommand{\TrafModelPF}{2.47}

\newcommand{\TrafModelOG}{65.2}
\newcommand{\TrafPilotOG}{67.7}
\newcommand{\TrafModelPG}{3.59}

\newcommand{\FrRa}{34}

\newcommand{\FrGaina}{2.38}
\newcommand{\FrRb}{55}

\newcommand{\FrGainb}{1.06}
\newcommand{\FrRc}{85}

\newcommand{\FrRd}{125}

\newcommand{\FrGaind}{1.21}
\newcommand{\FrRe}{173}

\newcommand{\FrDefault}{48}
\newcommand{\ESevNodes}{withheld, withheld, withheld}

\newcommand{\RsixALo}{1.14}
\newcommand{\RsixAHi}{1.16}

\newcommand{\PkSixPALo}{1.07}
\newcommand{\PkSixPAHi}{1.10}

\newcommand{\RsixBLo}{1.19}
\newcommand{\RsixBHi}{1.20}

\newcommand{\PkSixPBLo}{1.13}
\newcommand{\PkSixPBHi}{1.16}

\newcommand{\RsixCLo}{1.24}
\newcommand{\RsixCHi}{1.25}

\newcommand{\PkSixPCLo}{1.28}
\newcommand{\PkSixPCHi}{1.32}

\newcommand{\RsixDLo}{1.19}
\newcommand{\RsixDHi}{1.22}

\newcommand{\PkSixPDLo}{1.15}
\newcommand{\PkSixPDHi}{1.17}

\newcommand{\RsixELo}{1.16}
\newcommand{\RsixEHi}{1.20}

\newcommand{\PkSixPELo}{1.23}
\newcommand{\PkSixPEHi}{1.26}

\newcommand{\RsixFLo}{1.10}
\newcommand{\RsixFHi}{1.10}

\newcommand{\PkSixPFLo}{1.20}
\newcommand{\PkSixPFHi}{1.23}

\newcommand{\RsixGLo}{1.13}
\newcommand{\RsixGHi}{1.14}

\newcommand{\PkSixPGLo}{1.07}
\newcommand{\PkSixPGHi}{1.11}

\newcommand{\ESRsixLo}{1.10}
\newcommand{\ESRsixHi}{1.25}
\newcommand{\ESRetOLo}{0.81}
\newcommand{\ESRetOHi}{0.92}
\newcommand{\ESRetPLo}{0.94}
\newcommand{\ESRetPHi}{1.01}
\newcommand{\ESPkSixPLo}{1.07}
\newcommand{\ESPkSixPHi}{1.32}

\newcommand{\ESTfSixPLo}{35.4}
\newcommand{\ESTfSixPHi}{43.6}
\newcommand{\ESRfiveSmallLo}{1.05}
\newcommand{\ESRfiveSmallHi}{1.08}

\newcommand{\ESPtwoMedLo}{1.16}
\newcommand{\ESPtwoMedHi}{1.24}

\newcommand{\DramPGLo}{5.50}
\newcommand{\DramPGHi}{7.17}
\newcommand{\ESDramRedLo}{5}
\newcommand{\ESDramRedHi}{14}
\newcommand{\ESModelFitLo}{1.03}
\newcommand{\ESModelFitHi}{1.31}
\newcommand{\ESModelFitGLo}{1.53}
\newcommand{\ESModelFitGHi}{2.00}
\newcommand{\ESvOne}{fail}
\newcommand{\ESvTwo}{pass}
\newcommand{\ESvThree}{fail}
\newcommand{\ESvFour}{pass}
\newcommand{\PhCtwobEx}{1.249}
\newcommand{\PhCfourEx}{2.385}
\newcommand{\PhCfiveFrozen}{0.707}
\newcommand{\MinLoopMs}{260}
\newcommand{\DgFabSmallLo}{0.99}
\newcommand{\DgFabSmallHi}{1.00}
\newcommand{\DgLtwoSmallLo}{0.37}
\newcommand{\DgLtwoSmallHi}{0.42}
\newcommand{\DgLoneOSmallLo}{6}
\newcommand{\DgLoneOSmallHi}{36}
\newcommand{\DgLonePSmallLo}{59}
\newcommand{\DgLonePSmallHi}{74}
\newcommand{\DgLsOSmallLo}{3.6}
\newcommand{\DgLsOSmallHi}{7.4}
\newcommand{\DgLsPSmallLo}{1.8}
\newcommand{\DgLsPSmallHi}{2.4}

\newcommand{\DgTimeSmallHi}{1.02}

\newcommand{\DgLtwoLargeLo}{0.81}
\newcommand{\DgLtwoLargeHi}{0.97}

\newcommand{\ESMinLoopMs}{267}
\newcommand{\ESShortLoops}{57}
\newcommand{\ESLoops}{168}
\newcommand{\ESPthreeFailKs}{48, 55, 64, 125}
\newcommand{\ESRfiveMaxF}{1.034}
\newcommand{\CapErrXB}{$-0.7$}
\newcommand{\CapErrXC}{$-1.1$}
\newcommand{\CapErrXE}{$-3.0$}
\newcommand{\CapErrXF}{$+3.1$}
\newcommand{\CapErrXG}{$+26.9$}
\newcommand{\HeldMaxAbs}{3.1}
\newcommand{\CapKeightyfiveVsEightyone}{3.0}
\newcommand{\ESDclkFiveLo}{$+117$}
\newcommand{\ESDclkFiveHi}{$+154$}
\newcommand{\ESDclkSixLo}{$+121$}
\newcommand{\ESDclkSixHi}{$+349$}
\newcommand{\EtcCfiveLo}{6.6}
\newcommand{\EtcCfiveHi}{9.6}
\newcommand{\EtcPfiveLo}{0.98}
\newcommand{\EtcPfiveHi}{1.00}
\newcommand{\EtcPsixLo}{0.99}
\newcommand{\EtcPsixHi}{1.04}
\newcommand{\EtcQtwoMiss}{0.9799}
\newcommand{\MinOverEnd}{1.05}
\newcommand{\MinOverTheo}{1.04}
\newcommand{\ESRetPMidLo}{0.94}
\newcommand{\ESRetPMidHi}{0.99}
\newcommand{\EEiNodes}{withheld, withheld, withheld}
\newcommand{\EEiQTwoLo}{0.95}
\newcommand{\EEiQTwoHi}{1.03}
\newcommand{\EEiQFourLo}{0.87}
\newcommand{\EEiQFourHi}{0.98}
\newcommand{\EEiRsevenallLo}{1.09}
\newcommand{\EEiRsevenallHi}{1.21}
\newcommand{\EEiPkFourLo}{0.96}
\newcommand{\EEiPkFourHi}{1.23}

\newcommand{\EEiQthreeMedLo}{1.16}
\newcommand{\EEiQthreeMedHi}{1.21}
\newcommand{\EEivOne}{fail}
\newcommand{\EEivTwo}{pass}
\newcommand{\EEivThree}{pass}
\newcommand{\EEivFour}{pass}
\newcommand{\EEivFive}{pass}

\newcommand{\EEiDramPGHi}{228.6}
\newcommand{\EEiModelPG}{46.6}
\newcommand{\EEiFitSmallLo}{0.95}
\newcommand{\EEiFitSmallHi}{1.49}
\newcommand{\EEiFitLargeLo}{1.49}
\newcommand{\EEiFitLargeHi}{4.91}
\newcommand{\EEiTreeLo}{1.06}
\newcommand{\EEiTreeHi}{1.32}
\newcommand{\TtwActSixD}{1.12}

\newcommand{\TtwActSixG}{1.55}
\newcommand{\TtwSprSixG}{1.0}
\newcommand{\TtwActSevenD}{2.13}

\newcommand{\TtwActSevenF}{2.30}

\newcommand{\TtwActSevenG}{4.13}
\newcommand{\TtwSprSevenG}{4.1}
\newcommand{\TtwActSevenGo}{7.57}

\newcommand{\TtwvOne}{pass}
\newcommand{\TtwvTwo}{pass}
\newcommand{\RepThirtySmallLo}{1.14}
\newcommand{\RepThirtySmallHi}{1.21}
\newcommand{\RepThirtySevenF}{1.73}
\newcommand{\RepThirtySevenG}{2.68}

\newcommand{\RepFortySevenF}{1.75}
\newcommand{\RepFortySevenG}{3.31}
\newcommand{\EEiQFourSmallKLo}{0.87}
\newcommand{\EEiQFourSmallKHi}{0.95}
\newcommand{\EEiQoneOrigLo}{0.55}
\newcommand{\EEiQoneOrigHi}{1.22}
\newcommand{\ETfNodes}{withheld, withheld, withheld}
\newcommand{\ETfvOne}{pass}
\newcommand{\ETfvTwo}{fail}
\newcommand{\ETfvThree}{pass}
\newcommand{\ETfvFour}{pass}
\newcommand{\ETfGSevenLo}{0.94}
\newcommand{\ETfGSevenHi}{0.96}
\newcommand{\ETfFSevenLo}{0.90}

\newcommand{\ETfDSevenLo}{1.36}
\newcommand{\ETfDSevenHi}{1.45}
\newcommand{\ETfGSevenNLo}{80}
\newcommand{\ETfGSevenNHi}{176}
\newcommand{\ETfGSevenPLo}{43.8}
\newcommand{\ETfGSevenPHi}{44.7}
\newcommand{\ETfGSevenPred}{46.6}
\newcommand{\ETfActPLo}{1.00}
\newcommand{\ETfActPHi}{1.07}
\newcommand{\ETfActNLo}{3.58}
\newcommand{\ETfActNHi}{5.10}
\newcommand{\ETfRatioMidLo}{0.92}

\newcommand{\ETfRatioAllLo}{0.92}
\newcommand{\ETfRatioAllHi}{1.04}
\newcommand{\ETvSpLo}{1.009}
\newcommand{\ETvSpHi}{1.041}
\newcommand{\ETvPredA}{1.21}
\newcommand{\ETvMedA}{1.033}
\newcommand{\ETvPredB}{1.16}
\newcommand{\ETvMedB}{1.016}
\newcommand{\ETvPredC}{1.13}
\newcommand{\ETvMedC}{1.019}
\newcommand{\ETvvOne}{fail}
\newcommand{\ETvvTwo}{fail}
\newcommand{\ETvvThree}{pass}
\newcommand{\ETvNodes}{withheld, withheld, withheld}
\newcommand{\ETfFoldLo}{1.8}
\newcommand{\ETfFoldHi}{4.0}
\newcommand{\ETfGSixLo}{1.11}
\newcommand{\ETfGSixHi}{1.13}
\newcommand{\ETfDSixLo}{1.32}

\newcommand{\ETsRatioLo}{0.76}
\newcommand{\ETsRatioHi}{0.80}
\newcommand{\ETsVerdict}{$N_{TW}$ supported, barrier refuted}
\newcommand{\ETsNodes}{withheld, withheld, withheld}
\newcommand{\ETsA}{3.85}
\newcommand{\ETsEinf}{1.02}
\newcommand{\ETsMaxErr}{5.4}
\newcommand{\ESvMeasCTwo}{0.492}
\newcommand{\ESvPredCTwo}{0.506}
\newcommand{\ESvMeasATwo}{0.551}
\newcommand{\ESvPredATwo}{0.561}
\newcommand{\ESvMeasAOne}{0.328}
\newcommand{\ESvPredAOne}{0.338}

\newcommand{\ESvvOne}{pass}
\newcommand{\ESvvTwo}{pass}
\newcommand{\ESvvThree}{pass}
\newcommand{\ESvNodes}{withheld, withheld, withheld}
\newcommand{\CapNtwA}{0.60}

\newcommand{\CapNtwB}{0.64}

\newcommand{\CapNtwC}{0.67}

\newcommand{\CapNtwD}{0.73}

\newcommand{\CapNtwE}{0.73}

\newcommand{\CapNtwF}{0.67}

\newcommand{\CapNtwG}{0.73}

\newcommand{\CapNtwMissG}{19}

\newcommand{\ESvNodeGap}{0.025}
\newcommand{\ESvBarCTwo}{0.597}
\newcommand{\ESvBarATwo}{0.595}
\newcommand{\ESvBarAOne}{0.370}
\newcommand{\ESvBarPass}{2}
\newcommand{\PkDfmaDriftLo}{0.3}
\newcommand{\PkDfmaDriftHi}{0.6}

\newcommand{\EtoC}{48.7}

\newcommand{\EtoFrac}{77}
\newcommand{\EtoMtwoOzeroD}{13.4}
\newcommand{\EtoMtwoOzeroFortyD}{33.3}
\newcommand{\EtoMtwoMeasD}{25.1}
\newcommand{\EtoMtwoOzeroG}{49.3}
\newcommand{\EtoMtwoOzeroFortyG}{69.3}
\newcommand{\EtoMtwoMeasG}{69.5}

\newcommand{\EtoOnsetLo}{39}
\newcommand{\EtoOnsetHi}{47}

\newcommand{\EseBoth}{22}

\newcommand{\EsnvOne}{pass}
\newcommand{\EsnvTwo}{fail}
\newcommand{\EsnvThree}{fail}
\newcommand{\EsnvFour}{pass}
\newcommand{\EsnFortyBothLo}{17}
\newcommand{\EsnFortyBothHi}{21}
\newcommand{\EsnOneBothLo}{29}
\newcommand{\EsnOneBothHi}{30}

\newcommand{\EsnNodes}{withheld, withheld, withheld}

\newcommand{\EfoOneSevenThree}{15}

\newcommand{\EftActD}{87}
\newcommand{\EftActG}{73}
\newcommand{\EftLoneD}{0.6}
\newcommand{\EftLoneG}{32}
\newcommand{\EftLtwoD}{95}
\newcommand{\EftLtwoG}{95}
\newcommand{\EffTwo}{12.5}
\newcommand{\EftLtwoDb}{99}
\newcommand{\EftLtwoGb}{95}
\newcommand{\SensOneTwoFive}{33}
\newcommand{\SensSixFour}{31}
\newcommand{\MissTime}{23}

\newcommand{\EsnDiffLo}{$-13.6$}
\newcommand{\EsnDiffHi}{$-8.7$}
\newcommand{\EftActRatio}{0.84}
\newcommand{\EsxtLo}{3.6}
\newcommand{\EsxtHi}{5.2}
\newcommand{\EsxtvOne}{pass}
\newcommand{\EsxtvTwo}{pass}
\newcommand{\EsxtNodes}{withheld, withheld, withheld}
\newcommand{\EsfLo}{4.7}
\newcommand{\EsfHi}{6.9}
\newcommand{\EsfKLo}{3.2}
\newcommand{\EsfKHi}{4.0}
\newcommand{\EsfvOne}{fail (1 of 3 nodes)}
\newcommand{\EsfvTwo}{pass}
\newcommand{\EsfvThree}{pass}
\newcommand{\EhbA}{5.44}
\newcommand{\EhbEinf}{1.14}
\newcommand{\EhbMaxResid}{2.2}
\newcommand{\EhbMaxCapShift}{2.4}
\newcommand{\EhbCapA}{0.57}

\newcommand{\EhbCapB}{0.62}

\newcommand{\EhbCapC}{0.67}
\newcommand{\EhbCapTC}{0.670}
\newcommand{\EhbCapD}{0.74}

\newcommand{\EhbCapE}{0.73}

\newcommand{\EhbCapF}{0.67}
\newcommand{\EhbCapTF}{0.675}
\newcommand{\EhbCapG}{0.69}

\newcommand{\EhbMiss}{7.4}
\newcommand{\EhbMissTime}{8}
\newcommand{\EhbMissNLo}{6.9}
\newcommand{\EhbMissNHi}{7.9}
\newcommand{\EhbCtwoLo}{3.4}
\newcommand{\EhbCtwoHi}{4.6}
\newcommand{\EhbvOne}{pass}
\newcommand{\EhbvTwo}{pass}
\newcommand{\EhbvThree}{pass}
\newcommand{\EhbvFour}{pass}
\newcommand{\EhbOrigCapGLo}{0.65}
\newcommand{\EhbOrigCapGHi}{0.66}
\newcommand{\EhbNodes}{withheld, withheld, withheld}
\newcommand{\EcgG}{11.5}
\newcommand{\EcgOtherLo}{$-2.7$}
\newcommand{\EcgOtherHi}{0.4}
\newcommand{\EcgD}{$-2.2$}

\newcommand{\EcrGLo}{9.8}
\newcommand{\EcrGHi}{10.7}
\newcommand{\EcrDLo}{$-2.2$}
\newcommand{\EcrDHi}{$-0.4$}
\newcommand{\EcrOtherLo}{$-3.1$}
\newcommand{\EcrOtherHi}{0.9}
\newcommand{\EcrNodes}{withheld, withheld, withheld}
\newcommand{\EltCLo}{46}
\newcommand{\EltCHi}{50}

\newcommand{\EltvOne}{pass}
\newcommand{\EltvTwo}{pass}
\newcommand{\EltDev}{0.13}
\newcommand{\EltNodes}{withheld, withheld, withheld}
\newcommand{\EabStrGLo}{$-0.4$}
\newcommand{\EabStrGHi}{$-0.2$}
\newcommand{\EabAoneGLo}{10}
\newcommand{\EabAoneGHi}{11}
\newcommand{\EabAoneDLo}{5}
\newcommand{\EabAoneDHi}{6}
\newcommand{\EabAtwoGLo}{15}
\newcommand{\EabAtwoGHi}{17}
\newcommand{\EabAtwoDLo}{7}
\newcommand{\EabAtwoDHi}{9}
\newcommand{\EabRef}{refuted on every node}
\newcommand{\EabNodes}{withheld, withheld, withheld}
\newcommand{\EcbDLo}{3.6}
\newcommand{\EcbDHi}{6.0}
\newcommand{\EcbGLo}{9.0}
\newcommand{\EcbGHi}{9.6}
\newcommand{\EcbvOne}{pass}
\newcommand{\EcbvTwo}{pass}
\newcommand{\EcbvThree}{pass}
\newcommand{\EcbNodes}{withheld, withheld, withheld}
\newcommand{\EabStrDLo}{$-1.0$}
\newcommand{\EabStrDHi}{$-0.2$}
\newcommand{\EabDiffGLo}{15}
\newcommand{\EabDiffGHi}{17}
\newcommand{\EabSTwo}{failed on 2 of 3 nodes}
\newcommand{\EcxCpLo}{3.5}
\newcommand{\EcxCpHi}{5.5}
\newcommand{\EcxLdLo}{5.0}
\newcommand{\EcxLdHi}{6.7}
\newcommand{\EcxStLo}{1.4}
\newcommand{\EcxStHi}{3.8}
\newcommand{\EcxvOne}{fail on 2 of 3 nodes}
\newcommand{\EcxvTwo}{fail on 3 of 3 nodes}
\newcommand{\EcxvThree}{pass}
\newcommand{\EcxvFour}{pass}
\newcommand{\EcxNodes}{withheld, withheld, withheld}
\newcommand{\EbbCpALo}{12.5}
\newcommand{\EbbCpAHi}{16.5}
\newcommand{\EbbNcALo}{14.4}
\newcommand{\EbbNcAHi}{17.0}
\newcommand{\EbbCpCLo}{10.7}
\newcommand{\EbbCpCHi}{11.5}
\newcommand{\EbbNcCLo}{8.5}
\newcommand{\EbbNcCHi}{10.5}

\newcommand{\EbbCpGLo}{6.2}
\newcommand{\EbbCpGHi}{8.7}
\newcommand{\EbbNcGLo}{4.5}
\newcommand{\EbbNcGHi}{6.7}
\newcommand{\EbbvOne}{fail on 3 of 3 nodes}
\newcommand{\EbbvTwo}{fail on 3 of 3 nodes}
\newcommand{\EbbNodes}{withheld, withheld, withheld}
\newcommand{\EgcZeroLo}{0.92}
\newcommand{\EgcZeroHi}{0.94}
\newcommand{\EgcOneLo}{0.96}
\newcommand{\EgcOneHi}{0.99}
\newcommand{\EgcTwoLo}{0.99}
\newcommand{\EgcTwoHi}{1.01}
\newcommand{\EgcFourLo}{0.95}
\newcommand{\EgcFourHi}{0.97}
\newcommand{\EskWsixfourTwo}{226}
\newcommand{\EskWsixfourEight}{596}
\newcommand{\EskWfoureightTwo}{199}
\newcommand{\EskWfoureightSix}{571}
\newcommand{\EskPredSixfour}{1.52}
\newcommand{\EskPredFoureight}{1.05}
\newcommand{\EqaRLo}{1.06}
\newcommand{\EqaRHi}{1.24}
\newcommand{\EqbRLo}{2.05}
\newcommand{\EqbRHi}{2.21}
\newcommand{\EqaPctLo}{6}
\newcommand{\EqaPctHi}{24}
\newcommand{\EgcThreeEsLo}{0.92}
\newcommand{\EgcThreeEsHi}{0.93}
\newcommand{\EskShareFoureight}{8.0}
\newcommand{\EsyncShareLo}{49}
\newcommand{\EsyncShareHi}{75}
\newcommand{\EsyncLatTwo}{122}
\newcommand{\EsyncLatEight}{251}
\newcommand{\EsrShareLo}{48}
\newcommand{\EsrShareHi}{75}
\newcommand{\EsrFracLo}{1.9}
\newcommand{\EsrFracHi}{2.5}
\newcommand{\EsrWideLo}{104}
\newcommand{\EsrWideHi}{122}

\newcommand{\EpqPostLo}{122}
\newcommand{\EpqPostHi}{389}
\newcommand{\EpqRatioLo}{1.00}
\newcommand{\EpqRatioHi}{1.25}
\newcommand{\EpqPert}{8}
\newcommand{\EpqNodes}{withheld, withheld, withheld}
\newcommand{\EpqExLo}{312}
\newcommand{\EpqExHi}{324}
\newcommand{\EcgRatioLo}{1.06}
\newcommand{\EcgRatioHi}{1.93}
\newcommand{\EcgRunD}{2.8}
\newcommand{\EcgCleanD}{2.5}
\newcommand{\EcgRunG}{12.4}
\newcommand{\EcgCleanG}{4.6}
\newcommand{\EcgRunOne}{30.9}
\newcommand{\EcgCleanOne}{10.1}
\newcommand{\EcgSpill}{296}
\newcommand{\EnsGLo}{6.0}
\newcommand{\EnsGHi}{7.9}
\newcommand{\EnsNGLo}{$-2.2$}
\newcommand{\EnsNGHi}{1.4}
\newcommand{\EnsOneLo}{21.4}
\newcommand{\EnsOneHi}{23.4}
\newcommand{\EnsNoise}{2.5}
\newcommand{\EnsNodes}{withheld, withheld, withheld}
\newcommand{\ErlHLo}{9.7}
\newcommand{\ErlHHi}{11.5}
\newcommand{\ErlSLo}{10.9}
\newcommand{\ErlSHi}{14.0}
\newcommand{\ErlCLo}{4.3}
\newcommand{\ErlCHi}{4.5}
\newcommand{\ErlOneLo}{21}
\newcommand{\ErlOneHi}{23}
\newcommand{\ErlNodes}{withheld, withheld, withheld}
\newcommand{\ErlHtwoLo}{0.86}
\newcommand{\ErlHtwoHi}{1.00}
\newcommand{\EpqLatShift}{17}
\newcommand{\EreHLo}{90}
\newcommand{\EreHHi}{143}
\newcommand{\EreGainLo}{223}
\newcommand{\EreGainHi}{232}
\newcommand{\EreShareLo}{48}
\newcommand{\EreShareHi}{67}

\newcommand{\EreExcHi}{89}
\newcommand{\EwsEndLo}{0.63}
\newcommand{\EwsEndHi}{0.77}
\newcommand{\EwsPostLo}{0.27}
\newcommand{\EwsPostHi}{0.30}
\newcommand{\EicModLo}{1.47}
\newcommand{\EicModHi}{1.49}
\newcommand{\EicNulLo}{1.54}
\newcommand{\EicNulHi}{1.61}

\newcommand{\EicGerrHi}{1.8}
\newcommand{\EsdArrLo}{0.50}
\newcommand{\EsdArrHi}{0.57}
\newcommand{\EsdRelLo}{0.47}
\newcommand{\EsdRelHi}{0.48}
\newcommand{\EsdOne}{2.2}
\newcommand{\EdrAoneLo}{6.9}
\newcommand{\EdrAoneHi}{7.9}
\newcommand{\EdrAtwoLo}{8.6}
\newcommand{\EdrAtwoHi}{10.9}
\newcommand{\EdrSixteenLo}{3.3}
\newcommand{\EdrSixteenHi}{4.5}

\newcommand{\EsaBarrier}{268}
\newcommand{\EsaBarrierPct}{8.2}
\newcommand{\EsaChunkCone}{3275}
\newcommand{\EsaChunkCtwo}{2943}
\newcommand{\EsaSaveLo}{4.3}
\newcommand{\EsaSaveHi}{6.3}
\newcommand{\EsaClkLo}{1.56}
\newcommand{\EsaClkHi}{1.77}
\newcommand{\EsaSaveSame}{5.0}
\newcommand{\EsaLaunch}{0.29}
\newcommand{\EsaNoneBase}{0.3}
\newcommand{\EsaNodeMs}{0.6}
\newcommand{\EsaPlainNodeLo}{2}
\newcommand{\EsaPlainNodeHi}{3}
\newcommand{\EsaHGuard}{80}
\newcommand{\EsaHBig}{294}
\newcommand{\EsaHInstr}{23}
\newcommand{\EsaHBar}{44}
\newcommand{\EsaHChunkPct}{1.0}
\newcommand{\EsaHTime}{0.5}
\newcommand{\EsaOneBar}{52}
\newcommand{\EsaColdCtwo}{56}
\newcommand{\EsaBarDiff}{268}
\newcommand{\EsaReplayRest}{65}
\newcommand{\EsaCycOne}{14.3}
\newcommand{\EsaCycTwo}{1.1}
\newcommand{\EsaCycBar}{10.2}
\newcommand{\EsaTimeTwo}{1.4}
\newcommand{\EsaOneChunk}{469}
\newcommand{\EsaOneOther}{391}

\newcommand{\EsaTwoChunk}{32}
\newcommand{\EsaTwoOther}{342}
\newcommand{\EsaTwoDmma}{318}
\newcommand{\EsaHChunk}{37}
\newcommand{\EsaHOther}{176}
\newcommand{\EsaHDmma}{160}
\newcommand{\EsaTight}{1.83}
\newcommand{\EsaRate}{252.5}
\newcommand{\EsaCyc}{8.1}
\newcommand{\EsaRoof}{2855}
\newcommand{\EsaRoofNom}{2816}
\newcommand{\EsaRoofOverLo}{3.1}
\newcommand{\EsaRoofOverHi}{4.5}
\newcommand{\EsaReplay}{333}
\newcommand{\EsaQueue}{1334}
\newcommand{\EsaGateLo}{8.6}
\newcommand{\EsaGateHi}{10.1}

\newcommand{\OzGstar}{9}
\newcommand{\OzGstarCl}{11}

\newcommand{\OzRsix}{2.50}
\newcommand{\OzRsixLo}{2.48}
\newcommand{\OzRsixHi}{2.50}
\newcommand{\OzRfive}{1.86}
\newcommand{\OzRfiveLo}{1.86}
\newcommand{\OzRfiveHi}{1.87}
\newcommand{\OzRsixFifteen}{1.46}
\newcommand{\OzRfiveFifteen}{1.15}
\newcommand{\OzRsixEleven}{2.03}

\newcommand{\OzRiNineCv}{0.4}
\newcommand{\OzDrift}{1.000}
\newcommand{\OzErrNine}{3.0\times10^{-9}}
\newcommand{\OzErrFifteen}{8.6\times10^{-16}}
\newcommand{\OzGsNineN}{9}

\newcommand{\OzGsNineErr}{1.4\times10^{-9}}

\newcommand{\OzGsNineOverRi}{1.49}
\newcommand{\OzDmmaOverGs}{1.66}
\newcommand{\OzGsGemmOverRi}{1.27}
\newcommand{\OzGsImMs}{5.2}
\newcommand{\OzGsFifteenErr}{7.4\times10^{-16}}
\newcommand{\OzGsFifteenN}{15}
\newcommand{\OzGsFifteenOverRi}{1.28}
\newcommand{\OzGsFifteenOverDmma}{1.13}

\newcommand{\OzGsFiveFifteenOverRi}{0.98}
\newcommand{\OzRfiveEleven}{1.55}
\newcommand{\OzDmmaOverGsFive}{1.72}
\newcommand{\OzGsFifteenOverDmmaFive}{1.17}

\newcommand{\OzErrEleven}{1.3\times10^{-11}}
\newcommand{\OzPerCallOverRi}{34}
\newcommand{\OzPthreeGate}{1.5}
\newcommand{\OzEoneRatio}{2.4997}
\newcommand{\OzEoneGemmShare}{0.72}
\newcommand{\OzEoneDgemm}{1.47}
\newcommand{\OzKfourEightFive}{1.34}
\newcommand{\OzKfourEightFour}{3.31}

\newcommand{\OzUthreeBad}{24{,}576}
\newcommand{\OzUthreeFpErr}{7.3\times10^{-5}}
\newcommand{\OzUthreeFpErrFive}{1.3\times10^{-6}}
\newcommand{\OzIImax}{7.2\times10^{-16}}
\newcommand{\OzGcellUfour}{9}
\newcommand{\OzFmmErrUfour}{1.75\times10^{-7}}
\newcommand{\OzGcellUfive}{9}
\newcommand{\OzFmmErrUfive}{1.81\times10^{-7}}
\newcommand{\OzGcellCfour}{11}
\newcommand{\OzFmmErrCfour}{8.97\times10^{-8}}
\newcommand{\OzGcellCfive}{10}
\newcommand{\OzFmmErrCfive}{1.15\times10^{-7}}
\newcommand{\OzFmmErrLo}{8.97\times10^{-8}}
\newcommand{\OzFmmErrHi}{1.81\times10^{-7}}

\newcommand{\FmGmA}{1.54}

\newcommand{\FmGmB}{1.37--1.38}

\newcommand{\FmGmC}{1.23--1.24}

\newcommand{\FmGmLo}{1.2}
\newcommand{\FmGmHi}{1.5}

\newcommand{\FmGainLo}{1.0}
\newcommand{\FmGainHi}{2.2}

\newcommand{\FmShareLo}{0.17}
\newcommand{\FmShareHi}{0.73}

\newcommand{\FmShareMeanLo}{0.38}
\newcommand{\FmShareMeanHi}{0.47}

\newcommand{\FmPtwoPMeanLo}{0.39}
\newcommand{\FmPtwoPMeanHi}{0.40}

\newcommand{\FmCtwoBLo}{0.938}
\newcommand{\FmCtwoBHi}{0.955}

\newcommand{\FmCOneA}{3}
\newcommand{\FmCOneB}{3}
\newcommand{\FmCOneC}{3}
\newcommand{\FmCTwoA}{3}
\newcommand{\FmCTwoB}{0}
\newcommand{\FmCTwoC}{3}
\newcommand{\FmCThreeA}{3}
\newcommand{\FmCThreeB}{3}
\newcommand{\FmCThreeC}{3}
\newcommand{\FmCFourA}{3}
\newcommand{\FmCFourB}{3}
\newcommand{\FmCFourC}{3}
\newcommand{\FmCFiveA}{3}
\newcommand{\FmCFiveB}{3}
\newcommand{\FmCFiveC}{3}
\newcommand{\FmCSixA}{3}
\newcommand{\FmCSixB}{3}
\newcommand{\FmCSixC}{3}

\newcommand{\FmIso}{2.9--3.3}
\newcommand{\OaPops}{1.59}
\newcommand{\OaRlo}{1.49}
\newcommand{\OaRhi}{1.85}
\newcommand{\OaGemmOnly}{2.79}

\newcommand{\OaDthree}{yes}
\newcommand{\OaDrift}{1.0001}
\newcommand{\OaDfour}{no flag}

\newcommand{\SiGmA}{1.04--1.05}
\newcommand{\SiGmB}{1.07--1.08}
\newcommand{\SiGmC}{1.09--1.10}
\newcommand{\SiGmLo}{1.04}
\newcommand{\SiGmHi}{1.10}
\newcommand{\SiCellLo}{0.77}
\newcommand{\SiCellHi}{1.37}
\newcommand{\SiBelow}{13}
\newcommand{\SiCells}{54}
\newcommand{\SiShare}{0.33--0.86}

\newcommand{\KchainOneImad}{10.40}
\newcommand{\KchainOneLop}{10.30}
\newcommand{\KchainTwoImad}{6.62}
\newcommand{\KchainTwoLop}{6.27}
\newcommand{\KchainOneRatio}{0.987}
\newcommand{\KchainTwoRatio}{0.944}

\newcommand{\SplitSingleProbe}{0.521}
\newcommand{\SplitRetained}{0.764}
\newcommand{\SplitSerialCost}{6.52}
\newcommand{\SplitDualCost}{5.01}
\newcommand{\SplitSavedUs}{99.7}
\newcommand{\SplitSavedPct}{1.48}

\newcommand{\BarrierSplitSavedUs}{157.65}
\newcommand{\BarrierSplitSavedPct}{2.07}
\newcommand{\BarrierSplitRemoved}{22.09}

\newcommand{\TailOnUs}{143.425}
\newcommand{\TailOnPercent}{1.94}
\newcommand{\TailOnRemoved}{19.99}
\newcommand{\TailOffUs}{118.125}
\newcommand{\TailOffPercent}{1.76}
\newcommand{\TailOffRemoved}{29.22}
\newcommand{\TailInteractionUs}{+26.275}
\newcommand{\TailInteractionPp}{-8.9839}
\newcommand{\TailInteractionWholePp}{+0.1877}

\newcommand{\FpReps}{3}
\newcommand{\FpQOnePass}{3/3}
\newcommand{\FpQTwoPass}{3/3}
\newcommand{\FpQThreePass}{0/3}
\newcommand{\FpQFourPass}{0/3}
\newcommand{\FpQFivePass}{0/3}
\newcommand{\FpQSixPass}{0/3}
\newcommand{\FpQSevenPass}{0/3}
\newcommand{\FpQEightPass}{3/3}
\newcommand{\FpQNinePass}{0/3}
\newcommand{\FpQTenPass}{3/3}
\newcommand{\FpQElevenPass}{3/3}

\newcommand{\FpQOne}{1.000--1.002}

\newcommand{\FpQTwo}{1.000--1.034}

\newcommand{\FpQEleven}{1.000}
\newcommand{\FpQThreeAsPred}{23/24}

\newcommand{\FpQThreeMiss}{1.052}

\newcommand{\FpQThreeTcnEightFive}{1.51}
\newcommand{\FpQThreeOneSevenThreeLo}{1.89}

\newcommand{\FpQFourT}{5.35}

\newcommand{\FpQFourF}{0.984--0.985}

\newcommand{\FpQFiveFortyEight}{0.921--0.933}
\newcommand{\FpQFiveFortyEightBand}{[0.63, 1.06]}

\newcommand{\FpQFiveEightyFive}{1.053--1.056}
\newcommand{\FpQFiveEightyFiveBand}{[0.61, 0.90]}

\newcommand{\FpQSevenFortyEight}{0.686--0.688}
\newcommand{\FpQSevenFortyEightBand}{[0.34, 0.67]}

\newcommand{\FpQSevenEightyFive}{0.443--0.445}
\newcommand{\FpQSevenEightyFiveBand}{[0.29, 0.52]}
\newcommand{\FpQEightFortyEightLo}{1.702}

\newcommand{\FpQEightFortyEight}{1.702--1.932}
\newcommand{\FpQEightFortyEightBand}{[1.17, 1.94]}

\newcommand{\FpQEightEightyFiveHi}{2.090}
\newcommand{\FpQEightEightyFive}{2.064--2.090}
\newcommand{\FpQEightEightyFiveBand}{[1.48--1.49, 2.47--2.48]}

\newcommand{\FpQNineFortyEight}{1.004--1.018}

\newcommand{\FpQSevenTimeFortyEight}{0.773--0.784}

\newcommand{\FpQNineEightyFive}{1.141--1.148}

\newcommand{\FpQSevenTimeEightyFive}{0.480--0.483}

\newcommand{\FpQSixFortyEightSix}{0.975--0.976}
\newcommand{\FpQSixFortyEightSixBand}{[0.93, 1.40]}

\newcommand{\FpQSixFortyEightFive}{0.980--0.982}
\newcommand{\FpQSixFortyEightFiveBand}{[0.94, 1.32]}

\newcommand{\FpQSixEightyFiveSix}{0.913}
\newcommand{\FpQSixEightyFiveSixBand}{[1.03, 1.35]}

\newcommand{\FpQSixEightyFiveFive}{0.927--0.928}
\newcommand{\FpQSixEightyFiveFiveBand}{[1.02, 1.29]}
\newcommand{\FpQTenIn}{-2.4\times10^{-4}}
\newcommand{\FpQTenInBelow}{128}
\newcommand{\FpQTenOut}{4\times10^{-8}}

\newcommand{\FpPhGhzDmma}{1.96--1.97}

\newcommand{\FpPhGhzTc}{1.80--1.81}

\newcommand{\ETsMaxErrNow}{5.2}
\newcommand{\EcgRatioLoMeans}{1.06}
\newcommand{\EcgRatioHiMeans}{1.92}

\newcommand{\EstSLo}{2.0}
\newcommand{\EstSHi}{2.5}

\newcommand{\EstCLo}{0.75}
\newcommand{\EstCHi}{0.85}
\newcommand{\EstLo}{1.06}
\newcommand{\EstHi}{1.34}

\newcommand{\posthoc}{\textsc{post hoc}}

\newif\ifnodenames \nodenamesfalse  %
\newif\ifanon \anontrue  %
\newcommand{\nodesref}[1]{\ifnodenames\else three nodes\fi}
\newcommand{\rng}[1]{\csname #1Med\endcsname\,[\csname #1Min\endcsname, \csname #1Max\endcsname]}
\newcommand{\code}[1]{\texttt{#1}}
\newcommand{\x}{$\times$}
\definecolor{oiblue}{HTML}{0072B2}
\definecolor{oiverm}{HTML}{D55E00}
\definecolor{oigreen}{HTML}{009E73}

\title{FlashM2L: A Parity-Ordered FP64 Tensor-Core Multipole-to-Local Operator That Runs the Black-Box FMM Above the FP64 Vector Peak}
\author{Dezhen Lu}
\affiliation{%
  \institution{University of T\"ubingen}
  \country{Germany}}
\email{dezhen.lu@student.uni-tuebingen.de}
\author{Runguo Li}
\affiliation{%
  \institution{University of Illinois Urbana-Champaign}
  \country{USA}}
\email{runguol2@illinois.edu}
\author{Zixiang Ni}
\affiliation{%
  \institution{Xi'an Jiaotong University}
  \country{China}}
\email{nzx@stu.xjtu.edu.cn}
\author{Yuchen Tang}
\affiliation{%
  \institution{Zhejiang Sci-Tech University}
  \country{China}}
\email{2025337621094@mails.zstu.edu.cn}
\author{Jiaxing Yang}
\affiliation{%
  \institution{Fudan University}
  \country{China}}
\email{25213050443@m.fudan.edu.cn}
\author{Jiarui Guo}
\affiliation{%
  \institution{Nankai University}
  \country{China}}
\email{guojiarui@mail.nankai.edu.cn}

\begin{abstract}
In the black-box fast multipole method (bbFMM), multipole-to-local (M2L) translation is a dense sum of small operator products per target box.
Although Hopper's FP64 tensor-core instructions (DMMA) exceed the FP64 vector peak, this sum in its usual order is limited by HBM traffic.
The article presents FlashM2L, a target-centric DMMA operator whose tiling follows from register and shared-memory budgets and reproduces all seven pilot tilings.
A slab-reuse model chooses the term order before the run: grouping the terms by source parity cuts DRAM traffic \ESDramRedLo--\ESDramRedHi-fold.
On GH200, FlashM2L runs above the measured FP64 vector peak, a bound for any FP64-FMA implementation of the same multiply--adds: \XpkFiveLo--\XpkFiveHi\x{} that peak with its expansions in L2 and up to \ESPkSixPHi\x{} with them in HBM.
In a preregistered whole FP64 bbFMM written for this study, replacing its DFMA M2L kernels with FlashM2L speeds up the evaluation by up to \FmGmHi\x{} (geometric mean over sizes).
At the FMM's accuracy, an INT8 Ozaki-II residue form of the same sum is a further \OzRsixEleven--\OzRsix\x{} faster than DMMA as an operator at $K=173$.
Every preregistered criterion, with its frozen prediction and outcome, is in an appendix ledger.
\end{abstract}



\begin{document}
\maketitle

\section{Introduction}
The fast multipole method~\cite{greengard1987fast} evaluates far-field interactions by translating expansions.
Its
multipole-to-local (M2L) step carries most of the arithmetic in many variants.
Spherical-harmonic FMMs compute it with rotations,
which cost $O(p^3)$ instead of $O(p^4)$~\cite{white1996rotating}.
Kernel-independent FMMs use FFTs on small
blocks~\cite{ying2004kernel,malhotra2015pvfmm}.
The black-box FMM (bbFMM) of \citet{fong2009blackbox} keeps M2L
dense.
It interpolates the kernel at Chebyshev nodes and compresses the 316 M2L operators of a level with one shared SVD.
Every
interaction vector $v$ then becomes an $r\times r$ matrix $C_v$ acting on compressed coefficients.
PBBFMM3D~\cite{wang2021pbbfmm3d}
and the Chebyshev kernels of \citet{messner2012optimized} use this form.

On Hopper, FP64 matrix instructions (DMMA, \code{mma.sync.m16n8k8.f64}~\cite{nvidia_ptx}) have twice the FP64 vector rate.
NVIDIA
lists 67 and 34\,TFLOP/s for H100 SXM~\cite{nvidia_h100}.
On our GH200 nodes, the measured sustained DMMA peak is \PkEndDmmaMed\,TFLOP/s
and the FP64 vector (DFMA) peak is \PkDfmaMed\,TFLOP/s.
With its operands in HBM, a dense M2L in its usual order cannot use that rate,
because it is limited by memory traffic.
For this sum, we present FlashM2L, a DMMA operator whose parameters follow from resource budgets rather
than per-shape tuning.
We choose a reordering of the sum with a reuse model whose numerical predictions we froze before
measurement.

\paragraph{Contributions}
\begin{itemize}
\item \emph{Form.} Of three algebraic forms of the M2L sum, only the target-centric one can be compute-bound when its operands are
in HBM (\cref{sec:forms}).
\item \emph{Operator.} A target-centric DMMA kernel whose tiling follows from the register and shared-memory budgets; the two rules
reproduce \DeriveOK{} tilings reached by our pilots (\cref{sec:model}).
\item \emph{Model-selected order.} A slab-reuse model that selected, before the run, an ordering of the 189 terms by source parity.
Preregistered on three fresh nodes, the order cuts DRAM traffic \ESDramRedLo--\ESDramRedHi-fold and lifts the operator to
\ESPkSixPLo--\ESPkSixPHi\x{} the vector peak with its expansions in HBM (\cref{sec:results}).
\item \emph{Whole FMM.} The operator in a preregistered whole bbFMM of our own, \FmGmLo--\FmGmHi\x{} faster than with our DFMA
kernels (\cref{sec:fmm}).
\item \emph{Residue path.} An INT8 Ozaki-II form of the sum at the FMM's accuracy, \OzRsixEleven--\OzRsix\x{} faster than DMMA at
$K=173$ for the operator alone, separated from an off-the-shelf emulation library (\cref{sec:ozaki}).
\item \emph{Ledger.} Every preregistered criterion with its frozen form and outcome, failures included (Appendix~\ref{app:ledger}).
Model terms that failed their tests or were fitted after the fact, and the diagnostics of failed criteria, are ablations
(Appendix~\ref{app:abl}).
\end{itemize}

Most experiments measure the operator alone, on a uniform periodic tree with random operators and expansions; one
preregistered experiment places it in a whole bbFMM of our own (\cref{sec:fmm}), which is not a production code.
Tables~\ref{tab:ledger}--\ref{tab:ledgerfp} (Appendix~\ref{app:ledger}) list the preregistered batches run up to E133 and the
single-host repeat of E126, with frozen predictions and outcomes, failures included; Appendix~\ref{app:chains} contains E134--E138.
Readings that were not registered are marked \posthoc{} or ``after the fact'' in the text.

\section{Dense M2L Is 189 Small Operator Products per Target Box}\label{sec:m2l}
On a uniform octree level with $N=B^3$ boxes, M2L computes for every target box $t$
\begin{equation}
L_t \mathrel{+}= \sum_{v\in\mathcal{I}(t)} C_v\, M_{t+v},\label{eq:m2l}
\end{equation}
where $\mathcal{I}(t)$ holds the 189 children of the parent's 27 neighbours that are not neighbours of $t$.
It depends only on
the octant class $c\in\{0,1\}^3$ of $t$; over the 8 classes there are 316 distinct vectors.
The useful work is $2\cdot 189\,r^2$
FLOP per target; padding and cuBLAS halo columns are not counted.

\paragraph{Shapes.}
We recomputed bbFMM ranks for the $1/r$ kernel with PBBFMM3D's weighting and SVD truncation (\code{freerank.py}).
With $n$
Chebyshev nodes per dimension and tolerance $\varepsilon=10^{-n}$, the ranks are $r = \FrRa, \FrRb, \FrRc, \FrRd, \FrRe$ for
$n=4,\dots,8$.
PBBFMM3D's default $(n,\varepsilon)=(4,10^{-5})$ gives $r=\FrDefault$.
We study $K = 48, 55, 85, 125, 173$, plus
$64=4^3$ (uncompressed, $n=4$) and $81=(p+1)^2$ ($p=8$ spherical harmonics) as reference shapes.
The MMA k-step is 8, so the
kernel pads $K$ to $K_P = 8\lceil K/8\rceil$.

\begin{proposition}[Free rank]\label{prop:free}
To first order, the M2L time of a kernel that pads to $K_P$ depends on $K_P$, not on $r$.
Truncating the shared SVD at
$r=K_P$ instead of at the tolerance rank then discards fewer singular values at about the same M2L cost.
\end{proposition}
We measure the relative tail norm of the discarded singular values of the target-side SVD.
For the studied ranks it falls by
\FrGainb--\FrGaind\x{} ($r=55,85,125,173$); for $r=48=K_P$ there is nothing to gain, and the largest gain, \FrGaina\x, is at
$r=\FrRa$, a shape we did not run.
The U/V transforms grow with $r$.
The gain is small and applies to M2L only, not to the whole
FMM.

\paragraph{Scope.}
For spherical harmonics, a dense $81\times 81$ product needs about 2.4\x{} the multiply--adds of rotate--translate--rotate (our
estimate), so beating the vector peak is not enough there.
FFT-based kernel-independent FMMs use $8\times 8$ complex
blocks~\cite{malhotra2015pvfmm}.
Our claims concern bbFMM's compressed dense M2L.

\section{Only the Target-Centric Form Can Be Compute-Bound with Operands in HBM}\label{sec:forms}
Let $b=8$\,B per double and count compulsory traffic.

\emph{Per-vector GEMM.} For each $v$ and class, one GEMM $C_v\,[M_{t+v}]_t$ adds into $[L_t]_t$.
With $n$ targets it reads $C_v$
and the sources and reads and writes $L$: intensity $2K^2n/(b(K^2+3Kn)) \to K/12$ FLOP/B as $n$ grows.
At $K=81$ this is 6.75,
matching the 6.7 of our pre-study.
At 3.4\,TB/s of HBM bandwidth, this form cannot exceed $K\cdot 0.28$\,TFLOP/s, about 23 at
$K=81$.

\emph{Gather, then one GEMM.} Stacking a class's 189 operators gives $L_c = [C_{v_1}\cdots C_{v_{189}}]\cdot G$, where $G$ has $189K$ gathered rows.
Writing and reading $G$ costs $2\cdot 189 K n b$ bytes for $2\cdot 189 K^2 n$ FLOP: intensity at most $K/8$,
about 34\,TFLOP/s at $K=81$ on HBM, before the gather itself.
This form cannot pass the vector peak by much either.

\emph{Target-centric.} Keep $L_t$ in registers across all 189 terms and form $G$ implicitly, one k-step at a time.
Compulsory
traffic is $M$, $L$ and the operators once: $2\cdot189K^2N$ FLOP over $b(2KN+316K^2)$ bytes, about $189K/8$ FLOP/B, two orders of magnitude above the GPU's balance of 17--20\,FLOP/B.
When the operands live in HBM, only
this form can be compute-bound; when they fit in L2 (about 9\,TB/s), even the per-vector form is bounded only near
61\,TFLOP/s at $K=81$.
We model the target-centric form.

\section{A Parametric Model Fixes the Tiling by Resource Budgets and Names the Losses}\label{sec:model}
\subsection{Structure and derived parameters}
A CTA of $W=16$ warps owns $256/W_{PM}$ targets of one class.
Each warp owns one m16 tile of 16 targets and $N_{TW}$ of the
$K_P/8$ n8 output tiles; $W_{PM}$ warps share an m16 tile.
For each vector, the CTA streams $C_v$ into shared memory with
\code{cp.async}, double-buffered in chunks of $c$ k-steps. $C_v$ is pre-packed in fragment order, so one B fragment is 512
contiguous bytes, read without bank conflicts.
Each warp loads its A fragment (16 source rows) from L2 into registers one k-step
ahead and reuses it for its $N_{TW}$ MMAs.
One m16n8k8 instruction is 1024 multiply--adds per warp.

Two budgets fix the parameters.
\begin{itemize}
\item \emph{Registers.} 16 warps at one CTA per SM allow 128 registers per thread.
The accumulators take $8N_{TW}$ registers,
88 at $N_{TW}=11$.
We take $N_{TW}\le 11$ as the bound; it is an assumption informed by the pilots, not a register count, since
the compiler fills the 128-register cap and spills 44--96 bytes at every $N_{TW}$. $W_{PM}$ is then the smallest divisor of
$K_P/8$ with $K_P/(8W_{PM})\le 11$.
\item \emph{Shared memory.} Two chunks of $c\cdot K_P\cdot 64$ bytes must fit in 227\,KB, and $c$ must divide $K_P/8$; we take
the largest such $c$, which minimises barriers.
\end{itemize}
With that bound, the two rules reproduce \DeriveOK{} tilings that our pilots had arrived at (\cref{tab:derived}).
The binding constraints
differ by shape.
For $K_P\le 88$, one warp holds a whole output row and one chunk a whole operator.
At $K_P=128$ the register
budget halves the warp's tiles.
At $K_P=176$ the register budget does the same, and the divisor structure $22 = 2\cdot 11$
makes $c=2$ the largest chunk that fits in shared memory.

\begin{table}[t]\centering\small\setlength{\tabcolsep}{4pt}
\caption{Derived parameters. $n_b = c\,N_{TW}$ is the number of MMAs per warp between two CTA barriers. Cap: sustained
throughput at 32{,}768 boxes over the padded ceiling, measured; final: the measured cap in the final build (E75, three nodes).
The fitted efficiency forms and their predicted caps are in \cref{tab:params} (Appendix~\ref{app:abl-eff}).}\label{tab:derived}
\begin{tabular}{rrrrrrrr}\toprule
$K$ & $K_P$ & $N_{TW}$ & $W_{PM}$ & $c$ & $n_b$ & cap & final \\\midrule
48 & 48 & 6 & 1 & 6 & \NbA & \CapMeasA & \EhbCapA \\
55 & 56 & 7 & 1 & 7 & \NbB & \CapMeasB & \EhbCapB \\
64 & 64 & 8 & 1 & 8 & \NbC & \CapMeasC & \EhbCapC \\
81 & 88 & 11 & 1 & 11 & \NbD & \CapMeasD & \EhbCapD \\
85 & 88 & 11 & 1 & 11 & \NbE & \CapMeasE & \EhbCapE \\
125 & 128 & 8 & 2 & 8 & \NbF & \CapMeasF & \EhbCapF \\
173 & 176 & 11 & 2 & 2 & \NbG & \CapMeasG & \EhbCapG \\\bottomrule
\end{tabular}
\end{table}

\paragraph{Efficiency.} The measured caps in \cref{tab:derived} lie below the padded ceiling by a shape-dependent loss.
The wave
factor, $n_{\mathrm{CTA}}/(132\lceil n_{\mathrm{CTA}}/132\rceil)$, is \WaveEff{} for all shapes; for the remaining loss we have no
mechanistic model.
Two efficiency forms are recorded as ablations in Appendix~\ref{app:abl-eff}: a cost per CTA barrier, which two
preregistered tests did not support (E25, E26), and a form in $N_{TW}$, the MMAs that share an operand load, fitted after the fact,
confounded with the operator bytes each MMA copies, and missing $K=173$ by \EhbMiss\% in the final build (Appendix~\ref{app:k173}).
Neither form is used below: the tiling follows from the two budgets, and the term order from the reuse model.

\subsection{Reuse when the expansions do not fit in L2}\label{sec:reuse}
At 32{,}768 boxes, $M$ takes at most 46\,MB and the DMMA kernel's L2 hit rate is 96--99\% (ncu).
At 262{,}144 boxes, $M$ takes 101--369\,MB
and the source rows must be re-read.
Consider the wave of CTAs that works on one class.
For $W_{PM}=1$ it covers the whole class (128 CTAs on 132 SMs); for
$W_{PM}=2$ a class has 256 CTAs, so a wave covers about half of it and reads about half of each slab, in about 1.94 passes.
We
assume that the wave walks the class's list in near lockstep.
For vector $v$ it reads the rows $\{t+v\}$, which all lie in one
\emph{parity slab}: the boxes of parity $(c+v)\bmod 2$, a set of $N/8$ boxes, $S=(N/8)K_P b$ bytes.
Under LRU with capacity $C$, a
visit to a slab hits if the slabs visited since its last visit fit together with it.
Our original list loops over $d_z$, $d_y$,
$d_x$ with $d_x$ innermost, so consecutive vectors alternate source parity and the walk cycles through up to eight slabs.

The capacity $C$ in this model is an effective one, not the 60\,MiB of L2.
Our first choice, 40\,MB, made after seeing pilot data,
was too small: the M2L kernel's own miss fraction crosses one half at \EltCLo--\EltCHi\,MB (E83, exploratory), and that curve, carried
to $W_{PM}=2$, predicted $K=125$ and 173 within \EltDev{} in miss fraction (E84, preregistered).
Appendix~\ref{app:abl-cap} gives
these tests and the operator-read excess at $K=173$.
The proposition below needs only that one slab fits in L2.

\begin{proposition}[Parity-ordered sum]\label{prop:parity}
Since \cref{eq:m2l} is a sum, its terms may be reordered; only rounding changes.
If each class's list is stably sorted by source parity, a wave visits each of the 8 slabs once.
Under the model's assumptions
(LRU, lockstep waves), if one slab fits in L2, the DRAM traffic is about $8S$ per class plus the operators, independent of $C$.
\end{proposition}
For the six padded sizes this predicts \TrafModelPA, \TrafModelPB, \TrafModelPC, \TrafModelPD, \TrafModelPF{} and
\TrafModelPG\,GB, 6--19\x{} below the pilot's measurement in the original order.
At 32{,}768 boxes all of $M$ fits in L2, so the model predicts no change there, which
gives a control.
We preregistered these predictions (\cref{sec:e17}).

\section{Predictions, Code and Node-Selection Rules for Scored Runs}\label{sec:method}
\paragraph{Platform.}
Single GH200 GPUs (132 SMs, 60\,MiB L2, driver 580.196.07, CUDA 13.0, cuBLAS 13.1.1) in a Slurm cluster, one GPU per job.
In the
jobs, the L2 copy bandwidth is \CopyLtwoLo--\CopyLtwoHi\,TB/s and HBM \CopyHbmLo--\CopyHbmHi\,TB/s.

\paragraph{Peaks.}
Each job measures a DMMA m16n8k8 peak and a DFMA peak with register-resident microkernels at its start (about 300\,ms in E16 and E17) and, in E16 and E17, again at its end (about 1\,s).
In E14 the start peak was 5 launches; in E16 and E17 the timing loop was extended to about
300\,ms, starting from an idle GPU.
The FP64 vector peak in all ratios is the start-of-job DFMA value, \rng{PkDfma}\,TFLOP/s in
E16.
The end-of-job value is \PkDfmaDriftLo--\PkDfmaDriftHi\% higher.
The sustained DMMA peak is \rng{PkEndDmma}.
At 1.98\,GHz,
132 SMs give 33.5 and 66.9\,TFLOP/s.

\paragraph{Timing.}
Each variant is timed per launch with CUDA events, and we report the median.
Loops are extended toward 300\,ms based on one launch's duration.
In E16 every DMMA loop lasted
\DmmaWinFiveLo--\DmmaWinSixHi\,ms and the shortest DFMA loop \MinLoopMs\,ms.
In E17, \ESShortLoops{} of \ESLoops{} DMMA loops fell
short, down to \ESMinLoopMs\,ms, a deviation from its preregistration. cuBLAS is a CUDA graph timed
over 9 replays, \CubWinFiveLo--\CubWinFiveHi\,ms at 32{,}768 boxes and \CubWinSixLo--\CubWinSixHi\,ms at 262{,}144.
We expect, but
did not test, that short loops favour cuBLAS.
\code{nvidia-smi} samples SM clock and power every 50\,ms.
Re-aligned (E120, post hoc), E16's peaks are 0.97--1.02 of the per-clock maximum; clocks are coarse levels, power only indicative.

\paragraph{Correctness.}
For 538 targets per level, every variant is compared with a CPU FP64 reference: $\max|\Delta L|/\max|L| \le 10^{-13}$, padding
columns zero.
The worst value over all \TOneCount{} checks of E16 is \TOneWorst; all 168 checks of E17 pass.

\paragraph{Baselines.}
\code{dfma} uses the same split on FMA with 4 targets per lane and \code{double2} loads; \code{dfma8} uses 8 warps and an
$8\times N_{TW}$ tile per lane; \code{dfmas} stages $M$ through shared memory in a conflict-free layout.
\code{cublas} uses per-class halo-padded planes and one \code{cublasDgemmBatched} per vector over (class, z-plane), in a CUDA graph, including halo fill
and unpadding.
Its halo makes it compute \CubHaloFive\x{} (\CubHaloSix\x) the useful FLOP.
Counting that, it runs at
\CubEffFiveD\,TFLOP/s at $K=81$.
In our pre-study, under short timing loops, the same library reached 11.9\,TFLOP/s on a single
$81\times 81\times 262{,}144$ GEMM and 14.2 on the best batched form.

\paragraph{Preregistration.}
The main E14, E16 and E17 campaigns froze their criteria and recorded source and scoring hashes.
E14
and E16 followed 4 and 2 unscored pilots and set thresholds after them, with margins, so they are confirmatory replications.
E17
had no pilot: its predictions come from the model of \cref{sec:reuse} and an earlier pilot's profile.
Each of E14, E16 and E17 scored three distinct eligible nodes allocated by the scheduler.
The selection rules preceded allocation.
E119 also scored three.
E113, E114 and E117 used two workstations.
E129--E131, E133--E134 and E136--E138 each timed one GPU; E126-H1 timed one GPU three times.
E132 and E135 stopped at compile-time gates.
During E17 another of our jobs used a different GPU of \ifanon one of these nodes\else\fi.
Two duplicate E14 runs landed on an already used node and were not scored; they agree with the scored run
on that node within 1\% on most shapes.
Tables~\ref{tab:ledger}--\ref{tab:ledgerint} (to E133), \cref{tab:ledgerfp} (E126-H1) and Appendix~\ref{app:chains} (E134--E138) list the criteria.

\paragraph{Use of AI tools.}
The research ideas are the authors' own; AI assisted in designing and verifying the experiments and in polishing the paper (see the AI Usage Disclosure at the end of the article).

\section{DMMA Beats the Vector Peak in L2 and, Reordered by Parity, in HBM}\label{sec:results}

\begin{figure}[t]\centering
\begin{tikzpicture}
\begin{axis}[ybar, width=\linewidth, height=5.4cm, bar width=4pt, axis lines*=left, ymin=0, ymax=70, ylabel={useful TFLOP/s},
  xlabel={$K$}, symbolic x coords={48,55,64,81,85,125,173}, xtick=data, enlarge x limits=0.08,
  area legend, legend cell align=left, legend style={font=\fontsize{8}{9}\selectfont, at={(0.5,1.02)}, anchor=south, legend columns=2, draw=none},
  tick label style={font=\fontsize{6}{7}\selectfont}, label style={font=\fontsize{8}{9}\selectfont}]
\addplot[fill=black!15, draw=black] table[x=K, y=burst] {fig_tf.dat};
\addplot[fill=oiblue, draw=black] table[x=K, y=five] {fig_tf.dat};
\addplot[draw=oiverm, pattern=north east lines, pattern color=oiverm] table[x=K, y=six] {fig_tf.dat};
\addplot[fill=oigreen, draw=black, postaction={pattern=crosshatch dots, pattern color=black}] table[x=K, y=sixp] {fig_tf.dat};
\legend{burst{,} L2 (E14), {sustained, L2 (E16)}, {sustained, HBM (E16)}, {sustained, HBM, parity order (E17)}}
\draw[black, dashed] (rel axis cs:0,\PkDfmaMed/70) -- (rel axis cs:1,\PkDfmaMed/70);
\draw[black, dotted, thick] (rel axis cs:0,\PkEndDmmaMed/70) -- (rel axis cs:1,\PkEndDmmaMed/70);
\end{axis}
\end{tikzpicture}
\caption{DMMA M2L throughput, medians over three nodes per experiment. Dashed: FP64 vector peak (\PkDfmaMed). Dotted: sustained DMMA
peak (\PkEndDmmaMed).
``L2'' is 32{,}768 boxes, ``HBM'' 262{,}144.
Burst timing: Appendix~\ref{sec:burst}.}\label{fig:tf}
\Description{Grouped bar chart of useful TFLOP/s against K for four series: burst timing with expansions in L2 (E14), sustained timing in L2 (E16), sustained timing in HBM (E16), and sustained timing in HBM with the parity order (E17). A dashed horizontal line marks the FP64 vector peak and a dotted line the sustained DMMA peak.}
\end{figure}
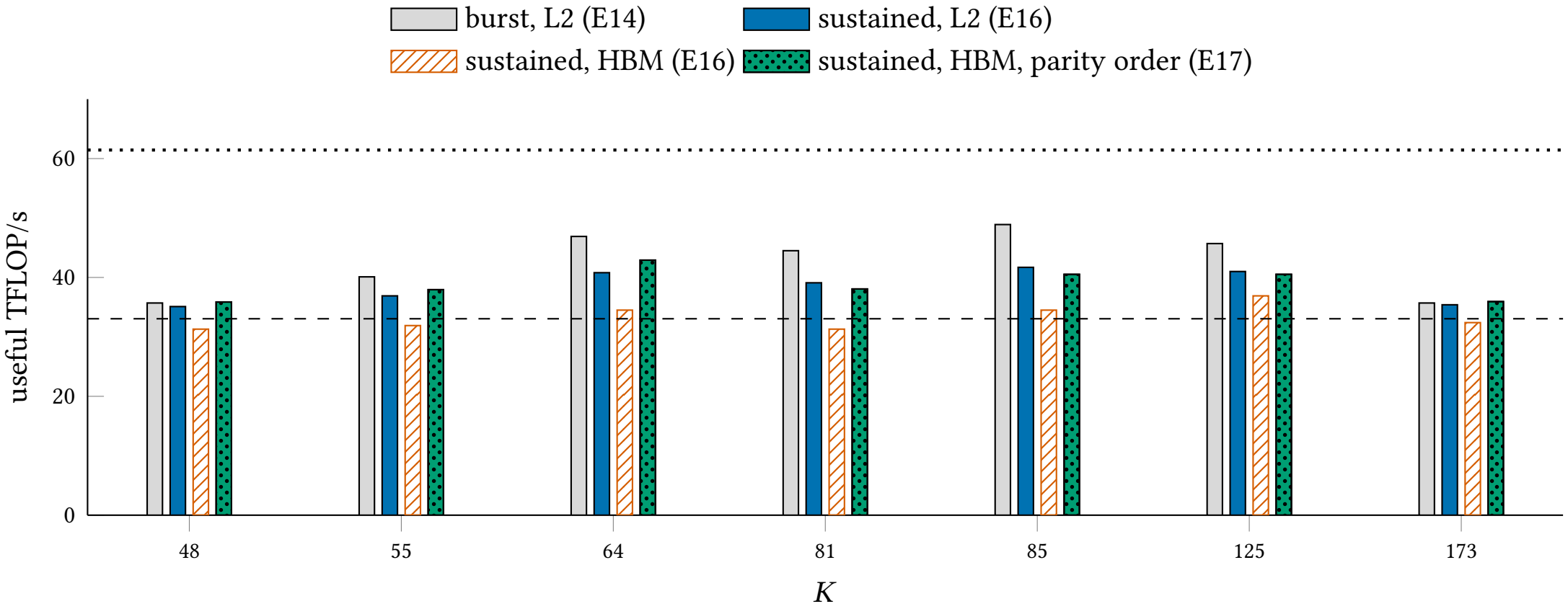

\begin{table*}[t]\centering\small
\caption{Sustained useful TFLOP/s of the DMMA kernel and ratios, medians over three nodes. E16 (original order) and, last
columns, E17 (parity order, 262{,}144 boxes).
``Peak'' is the job's FP64 vector peak.
The /cuBLAS column at 32{,}768 boxes divides
by cuBLAS timed in short loops.
Ratios to our own DFMA kernels are in \cref{tab:own}.}\label{tab:main}
\begin{tabular}{rr|rrr|rrr|rr}\toprule
& & \multicolumn{3}{c|}{E16, 32{,}768 boxes} & \multicolumn{3}{c|}{E16, 262{,}144 boxes} & \multicolumn{2}{c}{E17, 262{,}144} \\
$K$ & $K_P$ & TF & /peak & /cuBLAS & TF & /peak & /cuBLAS & /peak & /orig. \\\midrule
48 & 48 & \DmmaFiveAMed & \XpkFiveAMed & \XcubFiveAMed & \DmmaSixAMed & \XpkSixAMed & \XcubSixAMed & \PkSixPALo--\PkSixPAHi & \RsixALo--\RsixAHi \\
55 & 56 & \DmmaFiveBMed & \XpkFiveBMed & \XcubFiveBMed & \DmmaSixBMed & \XpkSixBMed & \XcubSixBMed & \PkSixPBLo--\PkSixPBHi & \RsixBLo--\RsixBHi \\
64 & 64 & \DmmaFiveCMed & \XpkFiveCMed & \XcubFiveCMed & \DmmaSixCMed & \XpkSixCMed & \XcubSixCMed & \PkSixPCLo--\PkSixPCHi & \RsixCLo--\RsixCHi \\
81 & 88 & \DmmaFiveDMed & \XpkFiveDMed & \XcubFiveDMed & \DmmaSixDMed & \XpkSixDMed & \XcubSixDMed & \PkSixPDLo--\PkSixPDHi & \RsixDLo--\RsixDHi \\
85 & 88 & \DmmaFiveEMed & \XpkFiveEMed & \XcubFiveEMed & \DmmaSixEMed & \XpkSixEMed & \XcubSixEMed & \PkSixPELo--\PkSixPEHi & \RsixELo--\RsixEHi \\
125 & 128 & \DmmaFiveFMed & \XpkFiveFMed & \XcubFiveFMed & \DmmaSixFMed & \XpkSixFMed & \XcubSixFMed & \PkSixPFLo--\PkSixPFHi & \RsixFLo--\RsixFHi \\
173 & 176 & \DmmaFiveGMed & \XpkFiveGMed & \XcubFiveGMed & \DmmaSixGMed & \XpkSixGMed & \XcubSixGMed & \PkSixPGLo--\PkSixPGHi & \RsixGLo--\RsixGHi \\\bottomrule
\end{tabular}
\end{table*}

\subsection{Expansions in L2 (32{,}768 boxes)}
Sustained, the kernel runs at \XpkFiveLo--\XpkFiveHi\x{} the job's vector peak over all shapes and nodes, and
\XpkFiveMidLo--\XpkFiveMidHi\x{} at $K=64,81,85$ (E16; E16 preregistered no criterion at this level, so these are post-hoc
evaluations).
The minimum is also \MinOverEnd\x{} the end-of-job DFMA peak and \MinOverTheo\x{} $132\cdot1.98\,\mathrm{GHz}\cdot128$\,FLOP.
A DFMA
kernel cannot exceed the vector peak on the same arithmetic, so on this GPU and at these sizes the DMMA kernel is faster than any
FP64-FMA implementation of the same multiply--adds, independent of how good our DFMA kernels are.
The margin is thin at the
ends: the smallest value, \SusMinTf\,TFLOP/s at $K=\SusMinTfK$, is about NVIDIA's 34\,TFLOP/s vector figure.
Against cuBLAS the
speed-up is \XcubFiveLo--\XcubFiveHi\x; ratios to our own DFMA kernels, which are weak, are in Appendix~\ref{app:abl-dfma}.

\subsection{Expansions in HBM, original order}
At 262{,}144 boxes the original order gives \XpkSixLo--\XpkSixHi\x{} the vector peak, below it on four of seven shapes, and
retains \RetLo--\RetHi{} of the L2-level throughput (E16, preregistered D1--D5, all passed).
At this level the vector-peak argument
no longer rules out a DFMA implementation that matches the kernel.
Measured in-kernel (E122, post hoc), the DMMA loops ran at \PbClkSixLo--\PbClkSixHi\,MHz
here against \PbClkFiveLo--\PbClkFiveHi\,MHz at 32{,}768 boxes; the per-clock retention is \PbPcRetLo--\PbPcRetHi{} (\PbInRunLo--\PbInRunHi{} within
E122's runs), so nearly all of the loss is a lower clock.
D5 (per-clock retention $\ge0.80$) passed; no verdict changes.

\subsection{The parity-ordered sum (E17)}\label{sec:e17}
\Cref{tab:main} (last columns) and \cref{fig:tf} show the preregistered test of \cref{prop:parity} on \nodesref{\ESevNodes}.
For $K_P\le128$, the DRAM reads with the parity order are \ESModelFitLo--\ESModelFitHi\x{} the model's prediction and
\ESDramRedLo--\ESDramRedHi\x{} below the original order.
At 262{,}144 boxes the parity order is faster on every node for
$K=55,64,81,85$ (medians \ESPtwoMedLo--\ESPtwoMedHi\x) and \ESRsixLo--\ESRsixHi\x{} faster on all seven shapes; retention of the
L2-level throughput rises from \ESRetOLo--\ESRetOHi{} to \ESRetPLo--\ESRetPHi, and the kernel now runs at
\ESPkSixPLo--\ESPkSixPHi\x{} the vector peak (\ESTfSixPLo--\ESTfSixPHi\,TFLOP/s; this ratio and the all-shape range were not
criteria); the report-only prediction of retention $\ge0.90$ at $K=64,81,85$ held (\ESRetPMidLo--\ESRetPMidHi).
Measured
in-kernel (E123, preregistered), the clock is higher with the parity order in all 21 shape--node cells (\ESDclkSixLo{} to
\ESDclkSixHi\,MHz) and the gain per clock is \EtcPsixLo--\EtcPsixHi{} (report only), so the gain is almost all clock; the clock
also rises at 32{,}768 boxes for $K\le64$, where DRAM traffic is small.
All verifications passed (P4).
Two of the four frozen
criteria failed.
At $K_P=176$ the DRAM reads are \DramPGLo--\DramPGHi\,GB, \ESModelFitGLo--\ESModelFitGHi\x{} the prediction,
beyond the frozen 1.5\x{} tolerance (P1).
The 32{,}768-box control fails on $K=\ESPthreeFailKs$ (P3): for $K\le64$ the parity
order is also \ESRfiveSmallLo--\ESRfiveSmallHi\x{} faster, and $K=125$ reaches \ESRfiveMaxF{} on one node, which the model does not
predict; up to about 8\% of the gain at 262{,}144 boxes may therefore come from an effect the model does not contain, and
retention, which divides it out, is the cleaner measure.
Both failures are in the ledger (\cref{tab:ledger});
Appendices~\ref{app:abl-e17} and~\ref{sec:e22} give the diagnostics.

\subsection{Tree depth (E18)}\label{sec:e18}
A real FMM runs M2L on every level, so we preregistered a test of the two ends we had not measured (E18, \nodesref{\EEiNodes}, no
pilot).
At 4{,}096 boxes a level has only 16 or 32 CTAs; the kernel splits each class's list over $S=128/n_{\mathrm{CTA}}$ grid
rows and adds into $L$ atomically.
At 2{,}097{,}152 boxes a wave covers only an eighth to a quarter of a class, so we extended the
reuse model to waves that cover a run of class-grid planes, with $(\text{slab},\text{plane})$ units in the LRU.
\begin{itemize}
\item \emph{Q2, 2{,}097{,}152 against 262{,}144 boxes (parity order): \EEivTwo,} \EEiQTwoLo--\EEiQTwoHi\x.
\item \emph{Q3, parity gain at 2{,}097{,}152 boxes: \EEivThree,} \EEiRsevenallLo--\EEiRsevenallHi\x{} on all shapes, medians
\EEiQthreeMedLo--\EEiQthreeMedHi{} on $K=55$--85.
\item \emph{Q4, 4{,}096 against 32{,}768 boxes: \EEivFour,} \EEiQFourLo--\EEiQFourHi\x; our stated expectation of 0.95--1.0
missed for $K\le85$ (\EEiQFourSmallKLo--\EEiQFourSmallKHi), which suggests the vector split costs more than the few microseconds we
estimated.
Level 4 alone runs at \EEiPkFourLo--\EEiPkFourHi\x{} the vector peak, below it only for $K=48$.
\item \emph{Q5, correctness: \EEivFive.}
\end{itemize}
Weighted by each level's work, $8^l$, the M2L throughput over levels 4 to $L$ for $L=5,6,7$ (parity order) is
\EEiTreeLo--\EEiTreeHi\x{} the vector peak over the seven shapes (reported only, not a criterion).
The traffic criterion at this level (Q1) failed for $W_{PM}=2$; Appendix~\ref{app:abl-q1} traces the miss to waves that lose
lockstep (E22, E24).

\section{In a Whole bbFMM, FlashM2L Speeds Up the Evaluation \texorpdfstring{\FmGmLo--\FmGmHi\x}{1.2--1.5x} over Our DFMA Kernels}\label{sec:fmm}
How much of the operator's gain survives in a whole evaluation was preregistered as E119 (three fresh nodes, six criteria per
rank, bands frozen after an unscored pilot).
E119 runs a complete FP64 bbFMM of our own on one GPU: uniform particles, $2^{18}$ to
$2^{23}$ of them with 8 to 256 per leaf, potential and force, with P2M, M2M, M2L, L2L, L2P and P2P as separate kernels and the
tree depth chosen per arm to minimise time.
The DMMA arm uses the final build in parity order at levels 5 and 6 and a new
coarse-level kernel below; the DFMA arm uses our best DFMA kernel per shape.
Timed alone in the same jobs, DFMA over DMMA for
the operator is \FmIso\x{} at levels 5 and 6 (\posthoc; above the own-DFMA operator ratios of \cref{tab:own} through the parity order and, at
$K=173$, through the final build).

In the whole evaluation the gain is \FmGmA, \FmGmB{} and \FmGmC\x{} for $K=48$, 85 and 173 (geometric mean over six sizes,
inside the frozen bands on all three nodes), and between \FmGainLo{} and \FmGainHi\x{} for single sizes.
It follows a sawtooth in
the problem size: at the best depth M2L takes \FmShareLo--\FmShareHi{} of the time (\FmShareMeanLo--\FmShareMeanHi{} on average)
and P2P most of the rest (\FmPtwoPMeanLo--\FmPtwoPMeanHi{} on average), and where both arms choose level 4 they run the same coarse
path, so the gain is 1.0 by construction.
The criteria for level ratios, stage sums, M2L shares, gains and chosen depths passed on
all three nodes for every rank; the sixth, which compares M2L inside the pipeline with M2L timed alone, failed at $K=85$ on all
three nodes (\cref{tab:ledger}).
P2P, P2M and L2P are our own kernels, M2M and L2L are dense GEMMs, and tree construction is not
timed, so E119 says how much the operator gain can matter in a simple FMM, not what it gives in a production code.

\paragraph{What this gain does and does not show.} The DFMA arm uses our own kernels, which reach only \BoneFiveLo--\BoneFiveHi{} of
the vector peak (Appendix~\ref{app:abl-dfma}).
Against an FP64 vector M2L at the vector peak, the operator's gain could not exceed
its ratios to that peak (\cref{sec:results}), so the whole-FMM gain would be smaller than \FmGmLo--\FmGmHi\x.
No external FMM
library was timed on the same problem.
Tree construction is not in the compared time, but the driver prints the time of its serial CPU counting sort.
Adding it to both arms at their evaluation-best depths (\posthoc) lowers the geometric-mean gain to \SiGmA, \SiGmB{} and \SiGmC\x{} for $K=48$, 85 and 173 (range over the three nodes), with single sizes between \SiCellLo{} and \SiCellHi\x{} (\SiBelow{} of \SiCells{} below 1), because the sort takes \SiShare{} of the DMMA arm's sort-included time.
The depths were not re-tuned for the sort-included time and no GPU tree build was timed, so this is not an end-to-end measurement.
E119 therefore shows how far the operator's gain carries through the other stages of a
simple FMM; it is not a production speedup.

\section{At the FMM's Accuracy, an INT8 Residue Sum Beats DMMA}\label{sec:ozaki}
Ozaki scheme II~\cite{ozaki2025scheme2,uchino2025int8} combines INT8 GEMMs modulo $G$ coprime moduli with a
Chinese-remainder reconstruction.
At $K=173$, $n=8$, CPU emulation of a whole FMM at depths 4--5 keeps the first four digits of
its FP64-M2L error (relative $\ell_2$, $\OzFmmErrLo$ to $\OzFmmErrHi$) with $G=\OzGstar$ for uniform, \OzGstarCl{} for clustered
points (E129).
Our kernel stacks the operators as in \cref{sec:forms} and sums all 189 terms in residue space before one
reconstruction per target.
A Hopper FP8 probe lost exactness in \OzUthreeBad{} of 24{,}576 outputs, and the FP8 residue M2L
differed from DGEMM by $\OzUthreeFpErr$ (E130).

On one GH200 outside the cluster, at the uniform-distribution accuracy tier ($G=9$), the residue kernel beats parity-ordered DMMA by
\OzRsix\x{} (\OzRsixLo--\OzRsixHi) at 262{,}144 boxes and \OzRfive\x{} at 32{,}768 (E131, five interleaved rounds); at the
clustered tier, by \OzRsixEleven\x{} and \OzRfiveEleven\x.
E129's single-run ratio, \OzEoneRatio\x, reached the edge of the predicted band.
Its predictions for the moduli count and
GEMM share both missed in the direction of a higher ratio.
At 262{,}144 boxes, the stacked GEMMul8 library accounts for
a \OzDmmaOverGs\x{} gain over DMMA, with another \OzGsNineOverRi\x{} from our kernel
against the preregistered \OzPthreeGate\x{} threshold (missed).
At DGEMM-level error ($G=15$), the gains against DMMA
are \OzRsixFifteen\x{} and \OzRfiveFifteen\x{} at the two sizes.
The FMM-specific choice is how to set $G$ from the error
budget.
\Cref{app:ozaki} gives the complete comparison and its measurement conditions.
FP32-class M2L (E126) meets the FMM's accuracy at $K\le85$ but was not faster than DMMA on one GH200; it is an ablation
(Appendix~\ref{app:abl-fp32}).
No whole-FMM time exists for the residue path.

\section{Related Work}
\citet{messner2012optimized} optimised Chebyshev M2L on CPUs by batching expansions per operator into BLAS-3
calls.
\citet{kailasa2024m2l} compare GEMM- and FFT-based M2L for kernel-independent FMMs on
CPUs.
The GPU FMM of \citet{kohnke2020gpu} for GROMACS uses spherical harmonics with structured $O(p^4)$
operators.
\citet{huang2025tensor} turn GEMV-based M2L into GEMM for tensor cores in a GROMACS FMM on H100, comparing
double, single, and single precision with tensor cores; we use FP64 tensor cores on bbFMM's dense
operators.
\citet{cui2024fp64tc} uses FP64 \code{mma.sync} for tensor-product operators of high-order finite elements on
A100.
The Ozaki scheme~\cite{ozaki2012error} emulates FP64 GEMM on integer or FP8 tensor
cores~\cite{ootomo2024dgemm,mukunoki2025fp8}; with INT8 and the CRT it beats native DGEMM on GH200 for large
matrices~\cite{uchino2025int8}, and it has been used in an application code~\cite{kawai2026openmx}.
\citet{mazumder2026bloats} set precision
by the error an application tolerates; \cref{sec:ozaki} does so for M2L.

\section{Limitations}
\begin{itemize}
\item \textbf{Not a production comparison.} The operator tests use random $C_v,M$ on a uniform periodic tree.
E119 adds our
single-GPU bbFMM for uniform particles, with P2P, P2M, L2P and dense M2M/L2L; tree construction and adaptive trees remain outside
its timing; adding E119's serial CPU tree sort lowers the whole-FMM gain to \SiGmLo--\SiGmHi\x{} (\cref{sec:fmm}, \posthoc).
No external FMM library was timed, so the paper reports no external time-to-solution.
\item \textbf{Weak baseline.} The whole-FMM gain is over our own DFMA kernels (\cref{sec:fmm}, Appendix~\ref{app:abl-dfma}); only
the comparisons with the vector peak are independent of them.
\item \textbf{An estimate, not a measurement: the residue path end to end.} The INT8 residue sum has no whole-FMM time.
If M2L
becomes $s$ times faster and the leaf size $q$ is re-chosen, a balance $T(q)=Aq+B/q$ moves the optimum to $q^*\propto1/\sqrt{s}$,
so the whole evaluation can gain at most about $\sqrt{s}$, times a factor $c<1$ for the stages that do not speed up (M2M, L2L, and
the extra boxes of smaller leaves).
With $s\approx\EstSLo$--\EstSHi{} (the residue ratios at $K=173$, \cref{sec:ozaki}, rounded) and an assumed $c$ of
\EstCLo--\EstCHi, which we have not measured, this gives about \EstLo--\EstHi\x{} over the DMMA FMM.
Reaching it requires an
adaptive tree, since a uniform octree changes $q$ only in steps of 8, and a baseline also run at its own best leaf size; it is a
bound under assumptions, not a measured or production speedup.
\item Tests cover one GPU type and levels 4--7 (coarser levels carry less than $8^{3-L}$ of the work).
The three-node main
campaigns, two-workstation ablations and single-GPU follow-ups have different replication counts (\cref{sec:method,app:k173}).
Level
6 in the original order is near the vector peak (\cref{sec:results}).
The $2.4\times$ rotation comparison estimates operation counts.
\item Burst and sustained runs used different node sets (Appendix~\ref{sec:burst}).
In E17, \ESShortLoops/\ESLoops{} DMMA windows
missed 300\,ms; 21/21 level-5 and 6/21 level-6 E16 cuBLAS windows fell below 300 ms (\cref{sec:method}).
\item The efficiency of the kernel has no mechanistic model (\cref{sec:model}, Appendix~\ref{app:abl-eff}); at $K=173$ the
after-the-fact $N_{TW}$ fit misses by \EhbMiss\% (Appendix~\ref{app:k173}).
\item The LRU reuse model assumes lockstep waves.
Under parity order, enforcing lockstep restores its $K_P=128,176$ predictions at
2{,}097{,}152 boxes (E22, E24).
At 262{,}144 boxes $K_P=176$ still misses near lockstep.
The gain of the parity order at 32{,}768
boxes for small $K$ was not predicted (P3 failed); its L1 explanation is post hoc.
\item \textbf{Integer emulation} (\cref{sec:ozaki}): one GH200 outside the cluster (900\,W); ratios on the power-capped cluster
nodes are unmeasured. $G$ from CPU emulation of uniform and clustered points at depths 4--5, timed at levels 5--6; FP8: cuBLASLt's
default only; no whole-FMM time.
\item E16's DMMA clocks are in-kernel probe readings from other nodes (E122); other clocks are 50\,ms \code{nvidia-smi} samples,
re-aligned after scoring (E120), so E17's clock differences are readings, not a measured mechanism.
\end{itemize}

\section{Conclusion}
FlashM2L shows that bbFMM's compressed dense M2L belongs on FP64 tensor cores: written target-centrically and with its 189 terms
ordered by source parity, the sum runs above the FP64 vector peak on GH200.
Chosen before the run by a slab-reuse model, this order cuts DRAM
traffic \ESDramRedLo--\ESDramRedHi-fold, and the operator then runs above the FP64 vector peak with its expansions in L2
(\XpkFiveLo--\XpkFiveHi\x) and in HBM (\ESPkSixPLo--\ESPkSixPHi\x), a peak that bounds any FP64-FMA implementation of the same
multiply--adds.
In a whole bbFMM it speeds up the evaluation \FmGmLo--\FmGmHi\x{} over our DFMA kernels, and at the
FMM's accuracy an INT8 residue form of the operator is a further \OzRsixEleven--\OzRsix\x{} faster than DMMA at $K=173$ on one
GH200.

Because FlashM2L makes M2L cheaper, the leaf size of an adaptive tree can be re-chosen around it.
The next step is to time that adaptive tree against a public FMM library on the same node, which would carry the operator result
to an external time-to-solution.

\section*{AI Usage Disclosure}
The research ideas are the authors' own.
AI assisted in designing and verifying the experiments and in polishing the paper.
AI also wrote the experiment code and ran the experiments.
Claude Opus 5.5 (Anthropic) wrote code and submitted the cluster jobs for E116, E118, E119 and E121--E123, and wrote the scoring scripts of E119 and E121--E123 and the post hoc clock-alignment script of E120.
Claude Sonnet 5.5 (Anthropic) wrote and ran the post hoc script that recomputes the whole-FMM gain with the serial CPU sort included (Section~\ref{sec:fmm}) and drafted the text that reports it.
Claude Opus 5.5 (Anthropic) reformatted the \LaTeX{} source to one sentence per line with a script, without changing any words.
Gemini 4 Hydrogen (Google AI Studio) wrote a referee-style review of an earlier draft.
Gemini 4 Neon (Google AI Studio) proposed nine sentence-level revisions to the abstract and Section~1; eight were adopted.

\bibliographystyle{ACM-Reference-Format}
\bibliography{references}

\appendix
\section{Preregistered Criteria, with Their Frozen Form and Outcome}\label{app:ledger}
Tables~\ref{tab:ledger}--\ref{tab:ledgerint} list the scored criteria, stated predictions and rules written before looking (E97, E99) from E13 to E133; E98, E106, E108, E112 and E120 are post hoc analyses, and E116 and E118 are exploratory, with gates and no scored criteria.
For E14, E16, E17 and E119 the denominator is three scored nodes.
E113, E114 and E117 have two.
The integer and inserted-chain follow-ups list single-GPU results or a failed static gate.
The later single-GPU follow-ups are not in these tables: E134's P1--P3, E135's joint gate and the frozen verdicts of E136--E138 are in Appendix~\ref{app:chains}, and E126's single-host repeat (E126-H1) is in \cref{tab:ledgerfp}.
``Post hoc'' marks values computed after scoring.

\paragraph{Supplementary archives} The manuscript archive's \code{evidence/} directory holds Figure~1's 105 timing rows and six peak readings (\code{figure1.csv}, \code{peaks.csv}, checked by \code{check\_figure1.py}), the scored E130 and E131 inputs with their frozen scorers (\code{E130/}, \code{E131/}), E126-H1's three repeat records with the E126 scorer and a reader that rescores them and regenerates the E126 numbers (\code{E126/}), and E138's timing records (\code{windows/}) with its frozen \code{paired.py} and \code{score.py}. A separate M2L reconstruction archive holds E119's sources, three-node records and frozen scorer for CPU replay (\code{E119/}; the rank-173 operator file was not recovered), E17's traffic counters (\code{e17-traffic.csv}) and the index of 222 legacy macros (\code{legacy-source-index.csv}), checked by \code{check\_m2l.py}. A separate E138 static archive holds the selected binaries, disassembly and gate records, checked by \code{check\_static.py}. Not in these archives: the E134--E137 timing records, the profiles and run records of the exploratory experiments (among them E48, E53 and E54), and E117's per-run times, source and binaries.

\begin{table*}[t]\centering\footnotesize
\caption{Preregistration ledger. Values are per-node minima over the listed shapes unless stated.}\label{tab:ledger}
\setlength{\tabcolsep}{3pt}\begin{tabular}{lp{5.6cm}p{3.5cm}p{3.7cm}}\toprule
ID & Criterion or prediction & Outcome & Note \\\midrule
E13 H1 & cuBLAS M2L GEMM $\le0.60\times$ DMMA peak at $p=8$ (go/no-go) & \EthirteenCublas/\EthirteenPeak{} = 0.19: go & one node, short loops, single GEMM \\
E14 C1 & correctness, 4 variants $\times$ 7 shapes & pass & 4 pilots before freezing \\
E14 C2a & DMMA $\ge1.00\times$ DFMA peak, 7 shapes & pass, \BurstXpkLo{} (burst) & post hoc sustained: \PhCtwoa \\
E14 C2b & $\ge1.25\times$ at $K=64,81,85$ & pass, \BurstXpkMidLo{} (burst) & post hoc sustained: \PhCtwobD{}--\PhCtwobEx, fails \\
E14 C3 & $\ge2.0\times$ cuBLAS & pass (burst) & post hoc sustained: \PhCthree \\
E14 C4 & $\ge2.4\times$ max(\code{dfma}, \code{dfma8}) & pass (burst) & post hoc: \PhCfourTwo; with \code{dfmas} \PhCfourEx, fails \\
E14 C5 & $\ge0.70$ of padded ceiling at $K=81,85$ & pass (burst) & post hoc sustained: \PhCfiveFrozen \\
E14 B1 & report only; predicted best DFMA $\le0.50\times$ peak & \BurstBoneLo--\BurstBoneHi{} (burst, 2 kernels) & cause located by ncu \\
E15 & exploratory: \code{dfmas} & L1 no longer limiting; FP64 pipe \NcuDfmasFpLo--\NcuDfmasFpHi\% & one node \\
E16 D1 & correctness, 2 levels $\times$ 7 shapes $\times$ 5 variants & pass, worst \TOneWorst & 2 pilots before freezing \\
E16 D2 & 262{,}144 boxes, 7 shapes: $\ge1.5\times$ cuBLAS & pass, \XcubSixLo & \\
E16 D3 & 262{,}144 boxes, 7 shapes: $\ge2.0\times$ best own DFMA & pass, \XownSixLo & \\
E16 D4 & 262{,}144 boxes, 7 shapes: $\ge0.90\times$ DFMA peak & pass, \XpkSixLo & \\
E16 D5 & per-clock retention $\ge0.80$ at $K=64,81,85,125$ & pass, 0.81 as scored, \PbPcRetDLo{} in-kernel clocks & post hoc (E120, E122): loss nearly all clock \\
E16 pred. & 262{,}144 boxes: 0.95--1.10$\times$ peak; 0.71--0.88 retention; clock 1.45--1.67\,GHz near 550\,W (power-capped) & \XpkSixLo--\XpkSixHi; \RetLo--\RetHi; clocks \PbClkSixLo--\PbClkSixHi\,MHz (in-kernel, E122), up to \PowSixHi\,W & peak and retention ranges exceeded; clock in range at $K=\PbPredIn$, up to \PbPredBelowBy\,GHz below at $K=\PbPredBelow$, above at $K=\PbPredAbove$ \\
E17 P1 & DRAM, parity order $\le1.5\times$ model and $\le0.25\times$ original, 6 $K_P$ & \ESvOne: $K_P=176$ at \ESModelFitGLo--\ESModelFitGHi$\times$ model & other $K_P$: \ESModelFitLo--\ESModelFitHi$\times$ \\
E17 P2 & 262{,}144 boxes, $K=55,64,81,85$: speed-up $>1$ per node, median $\ge1.03$ & \ESvTwo, medians \ESPtwoMedLo--\ESPtwoMedHi & no pilot \\
E17 P3 & control, 32{,}768 boxes: $0.97\le$ speed-up $\le1.03$, 7 shapes & \ESvThree{} on $K=\ESPthreeFailKs$ (up to \ESRfiveSmallHi) & post hoc: L1 reuse (ncu); cross-partition hypothesis rejected \\
E17 P4 & correctness, 56 checks per node & \ESvFour & \\
E17 report & retention $\ge0.90$ at $K=64,81,85$ & held, \ESRetPMidLo--\ESRetPMidHi & not a criterion \\
E17 mech. & lower DRAM traffic lowers power and raises the clock & clock up in all cells (\ESDclkSixLo{} to \ESDclkSixHi\,MHz, re-aligned) & DRAM-power path not shown \\
E17 setup & every timing loop $\ge300$\,ms & \ESShortLoops/\ESLoops{} loops shorter, minimum \ESMinLoopMs\,ms & deviation; fixed in E18 \\
E18 Q1 & 2{,}097{,}152 boxes: DRAM (parity) $\le1.5\times$ model, original in $[0.5,2]\times$ model & \EEivOne: $K_P=128,176$ at \EEiFitLargeLo--\EEiFitLargeHi$\times$ & $K_P\le88$: \EEiFitSmallLo--\EEiFitSmallHi$\times$ \\
E18 Q2 & 2{,}097{,}152 vs 262{,}144 boxes in $[0.93,1.05]$ & \EEivTwo, \EEiQTwoLo--\EEiQTwoHi & no pilot \\
E18 Q3 & parity gain at 2{,}097{,}152, $K=55$--85: $>1$, median $\ge1.05$ & \EEivThree, medians \EEiQthreeMedLo--\EEiQthreeMedHi & \\
E18 Q4 & 4{,}096 vs 32{,}768 boxes in $[0.85,1.02]$ & \EEivFour, \EEiQFourLo--\EEiQFourHi & split $S=4,8$ \\
E18 Q5 & correctness, 112 checks per node & \EEivFive & \\
E18 pred. & level 4: 0.95--1.0 of level 5 & \EEiQFourSmallKLo--\EEiQFourSmallKHi{} for $K\le85$ & missed \\
E22 D1 & lockstep where the model held: $\le2.5$ active slabs (262{,}144, $K_P=88$) & \TtwActSixD & \TtwvOne\\
E22 D2 & no lockstep where it failed: $\ge3.5$ active slabs (2{,}097{,}152, $K_P=176$) & \TtwActSevenG & \TtwvTwo\\
E24 G1 & enforced lockstep: DRAM $\le1.5\times$ model (262{,}144 and 2{,}097{,}152 boxes, 6 $K_P$) & $K_P=176$: \ETfGSevenLo--\ETfGSevenHi$\times$; $K_P=88$: \ETfDSevenLo--\ETfDSevenHi$\times$ & \ETfvOne\\\bottomrule
\end{tabular}
\end{table*}

\begin{table*}[t]\centering\small
\caption{Preconditions and scored predictions (continued).}\label{tab:ledgerb}
\setlength{\tabcolsep}{3pt}\begin{tabular}{lp{5.5cm}p{3.5cm}p{3.7cm}}\toprule
ID & Criterion or prediction & Outcome & Note \\\midrule
E24 G2 & throughput persistent/normal in $[0.97,1.10]$ & \ETfRatioAllLo--\ETfRatioAllHi & \ETfvTwo\\
E24 G3 & active slabs $\le2.0$ (2{,}097{,}152, $K_P=176$) & \ETfActPLo--\ETfActPHi & \ETfvThree\\
E24 G4 & correctness & all pass & \ETfvFour\\
E25 V1 & two operators per chunk: speed-up $\ge1.05$ at $K=48,55,64$ & \ETvSpLo--\ETvSpHi & \ETvvOne\\
E25 V2 & speed-up within 0.08 of \ETvPredA/\ETvPredB/\ETvPredC & \ETvMedA/\ETvMedB/\ETvMedC & \ETvvTwo\\
E25 V3 & correctness & all pass & \ETvvThree\\
E26 W1/W2 & half $N_{TW}$ at equal $n_b$: $\le0.95$ ($N_{TW}$) vs $[0.97,1.03]$ (barrier) & \ETsRatioLo--\ETsRatioHi & $N_{TW}$ supported (confounded, E92) \\
E27 X1 & post-hoc $N_{TW}$ model, $N_{TW}=2,1$: ratios within 0.06 of \ESvPredCTwo/\ESvPredATwo/\ESvPredAOne & \ESvMeasCTwo/\ESvMeasATwo/\ESvMeasAOne & \ESvvOne\\
E27 X2/X3 & ordering; correctness & as predicted; all pass & \ESvvTwo/\ESvvThree\\
E39 P1 & private operators and $M$ slow $K=48$ by $\ge15$\% & \EsnFortyBothLo--\EsnFortyBothHi\% & \EsnvOne\\
E39 P2/P3 & $K=173$ saturated: $\le7$\%, and $\ge10$ points below $K=48$ & \EsnOneBothLo--\EsnOneBothHi\%; difference \EsnDiffLo{} to \EsnDiffHi{} points & \EsnvTwo/\EsnvThree\\
E39 P4 & correctness & all pass & \EsnvFour\\
E60 P1 & hoisted address arithmetic speeds $K=173$ ($c=2$) by $\ge3$\% & \EsxtLo--\EsxtHi\% & \EsxtvOne\\
E60 P2 & correctness & all pass & \EsxtvTwo\\
E65 Q1 & also constant grid index, unrolled copy: $K=173$ faster by $\ge5$\% & \EsfLo--\EsfHi\% & \EsfvOne\\
E65 Q2 & $K=64$, $c=2$ cost $\le6$\% & \EsfKLo--\EsfKHi\% & \EsfvTwo\\
E65 Q3 & correctness & all pass & \EsfvThree\\
E75 S1 & final build, \cref{eq:ntw} refitted on six shapes: $K=173$ misses by 2--11\% & \EhbMiss\% & \EhbvOne\\
E75 S2 & refit within 6\% on the six shapes & \EhbMaxResid\% & \EhbvTwo\\
E75 S3 & $K=125$: $c=2$ costs 1--8\% against $c=8$ & \EhbCtwoLo--\EhbCtwoHi\% & \EhbvThree\\
E75 S4 & correctness & all pass & \EhbvFour\\
E84 P1 & $W_{PM}=2$ slab lists: miss fraction within 0.15 of E83's curve at $w=nS\cdot132/256$ & max \EltDev & \EltvOne\\
E84 P2 & closer than the whole-slab reading at the four discriminating points & every point, every node & \EltvTwo\\
E91 S1 & L2-sourced copies recover $\ge2$\% at $K=173$ (operator streaming) & \EabStrGLo{} to \EabStrGHi\% & refuted\\
E91 S2 & control: L2-sourced copies change $K=81$ by at most 0.5\% & \EabStrDLo{} to \EabStrDHi\% & \EabSTwo\\
E91 S3/S4 & chunk machinery ($A_2-A_3$) within the $c$ bound; $K=81$ $A_2\le1.5$\% & $K=173$ \EabDiffGLo--\EabDiffGHi\%, $K=81$ \EabAtwoDLo--\EabAtwoDHi\% & fail\\
E92 X1 & second copy slows $K=81$ by 2.5--7.5\% & \EcbDLo--\EcbDHi\% & \EcbvOne\\
E92 X2 & second copy slows $K=173$ by 5--15\% & \EcbGLo--\EcbGHi\% & \EcbvTwo\\
E93 Y1 & $K=81$: shared-memory writes alone cost 2--8\% & \EcxStLo--\EcxStHi\% & \EcxvOne\\
E93 Y2 & $K=81$: global loads alone cost $\le1.5$\% & \EcxLdLo--\EcxLdHi\% & \EcxvTwo\\
E93 Y3/Y4 & copy replicates E92; correctness & \EcxCpLo--\EcxCpHi\%; all pass & \EcxvThree/\EcxvFour\\
E96 V1 & with copies kept, barriers nearly free at $K=48$, 64 & \EbbCpALo--\EbbCpAHi, \EbbCpCLo--\EbbCpCHi\% & \EbbvOne\\
E96 V2 & the same at $K=173$ & \EbbCpGLo--\EbbCpGHi\% & \EbbvTwo\\
E102 W1/W2 & lockstep lowers $K=173$ slab-list traffic by $\ge0.3$ points; leaves 1.005--1.016 & 0.13--0.51 points; 1.009--1.011 & fail (2 of 3)/pass\\
E97 & rule: barrier cost a fixed fraction ($K=48$, 64 ratios $\le1.6$) or per barrier ($\ge2.5$) & \EqaRLo--\EqaRHi, \EqbRLo--\EqbRHi & inconclusive\\
E98 & post hoc: $K=173$/$K=81$ ratio, copies and barriers removed & \EgcTwoLo--\EgcTwoHi & post hoc\\
E99 & rule: wait ratio in $[1.4,2.6]$ ($K=64$) and $[1.8,3.6]$ ($K=48$) & 2.64, 2.87 & inconclusive\\\bottomrule
\end{tabular}
\end{table*}

\begin{table*}[t]\centering\small
\caption{Preconditions and scored predictions (continued, E103--E118).}\label{tab:ledgerc}
\setlength{\tabcolsep}{3pt}\begin{tabular}{lp{5.6cm}p{3.5cm}p{3.7cm}}\toprule
ID & Criterion or prediction & Outcome & Note \\\midrule
E104 R1--R3 & E100 again: shares within 10 points; latency ratios $\ge1.6$, 1.3; wide 95--135 cycles, width-8 1.6--2.6\% of period & \EsrShareLo--\EsrShareHi\%; \EsrFracLo--\EsrFracHi\% & pass on 3 of 3\\
E105 Q0--Q2 & post-load release $\le60$ cycles (drain); $K=81$, 85 closed within 10\%; timestamp perturbs chunk $\le1.5$\%, end release $\le10$\% & \EpqPostLo--\EpqPostHi{} cycles; up to \EpqPert, \EpqLatShift\% & Q0 fail on 3 of 3: no verdict\\
E106 & post hoc: timed per-chunk / untimed whole-kernel saving; untimed vs E91 at $K=173$ & \EcgRatioLo--\EcgRatioHi{} (ratio first; \EcgRatioLoMeans--\EcgRatioHiMeans{} mean first); \EcgRunG{} vs \EcgCleanG\% & post hoc\\
E107 R1--R3 & timestamp code compiled out $\equiv$ E91 ($\pm1.5$); gap $\ge4$, 10 points; controls $\pm2$ & \EnsGLo--\EnsGHi, \EnsOneLo--\EnsOneHi{} points; noise \EnsNoise & R2 pass on 3 of 3; R1, R3 fail on 2 of 3\\
E109 H1--H3 & hoisted pointers: $|f_h-f_c|\le3.5$ points at $K=173$; A1 cost $\le0.4\times$; $K=64$, $c=1$ gap $\ge10$ & \ErlHLo--\ErlHHi\%; \ErlHtwoLo--\ErlHtwoHi$\times$; \ErlOneLo--\ErlOneHi{} points & H1, H2 fail on 3 of 3; H3 pass on 3 of 3\\
E108, E112 & post hoc SASS: unrolling and spills; pointer reload before the release timestamp & structural & post hoc\\
E110 & which timestamp site carries $K=173$'s cost: post-load ($\ge0.6$) or end & end \EwsEndLo--\EwsEndHi, post \EwsPostLo--\EwsPostHi & end on 2 of 2 (pair)\\
E111 Q1--Q3 & cost $\propto$ added loop instructions: $\ge20$/28 within 2\%; beats null; $K=173$ within 1.5\% & \EicModLo--\EicModHi{} vs \EicNulLo--\EicNulHi\%; $K=173$ up to \EicGerrHi\% & Q1, Q2 pass, Q3 fail on 2 of 2\\
E113 R1--R3 & pointers read once: release $\le100$ cycles; timed build $\pm10$\% of E104; $K=81$, 85 drop $\ge200$ & \EreHLo--\EreHHi; \EreGainLo--\EreGainHi{} cycles & R1 fail, R2, R3 pass on 2 of 2\\
E114 & end-of-chunk cost: arrival side $\ge0.6$ (critical path) vs split & arrival \EsdArrLo--\EsdArrHi, release \EsdRelLo--\EsdRelHi & split on 2 of 2 (pair)\\
E115 B1/B2 & bare barrier: residual 35--70 cycles; independent of work ($\pm15$) & 29, $-4$, $-26$ cycles & fail on 2 of 2 (pair)\\
E117 P1--P3 & 64 int instrs: barrier build $+2.3$--9.2\%; barrier-free $\le$ half; 16 instrs $\le2$\% & \EdrAoneLo--\EdrAoneHi, \EdrAtwoLo--\EdrAtwoHi, \EdrSixteenLo--\EdrSixteenHi\% & P1 pass, P2, P3 fail on 2 of 2\\
E116, E118 & exploratory PC sampling, $K=173$, $c=2$; gates only: timing gap reproduced & \EsaGateLo--\EsaGateHi\%, \EsaTimeTwo\% barrier-free & no scored criteria; one profiled node each\\
E103 U1/U2 & E76 again: $K=173$ gap $\ge6$\%; $K=81$ within $\pm2$\% & \EcrGLo--\EcrGHi\%; \EcrDLo{} to \EcrDHi\% & U1 pass on 3 of 3; U2 fail on 1 of 3\\
E121 Q1/Q2 & \code{nvidia-smi} clock vs.\ \code{clock64}/\code{globaltimer}: median gap $\le2$\%; best lag within $\pm150$\,ms & $\le0.8$\%; $-30$ to 0\,ms & pass on 3 of 3; only 1.81--1.99\,GHz covered\\
E122 Q1 & \code{nvidia-smi} window mean vs.\ in-kernel clock, E16's loops $\le1.78$\,GHz: median gap $\le2$\% & \PbQoneLo--\PbQoneHi; below 1.5\,GHz smi \PbSmiLowLo--\PbSmiLowHi\% high & fail on 2 of 2 counted (2 nodes failed a gate)\\
E123 Q1/Q2 & E17 orders, in-kernel clock: o1 above o0 at 262{,}144 boxes, 7 shapes; at 32{,}768, $K\le64$: per-clock $0.98$--$1.03$, clock $\ge1.02\times$ & \ESDclkSixLo{} to \ESDclkSixHi\,MHz; \EtcPfiveLo--\EtcPfiveHi, $+$\EtcCfiveLo--\EtcCfiveHi\% & Q1 pass on 3 of 3; Q2 pass on 2 of 3\\
E119 C1 & whole bbFMM: isolated M2L time level 4 / level 5 in $[0.6,1.1]$ ($K=173$: $[0.3,0.7]$) & \FmCOneA, \FmCOneB, \FmCOneC{} of 3 ($K=48,85,173$) & coarse kernel new in E119 \\
E119 C2 & M2L in pipeline / isolated, levels 5 and 6, median in $[0.95,1.15]$ & \FmCTwoA, \textbf{\FmCTwoB}, \FmCTwoC{} of 3 & $K=85$ fails: \FmCtwoBLo--\FmCtwoBHi; aggregation chosen after the pilot \\
E119 C3 & total time / sum of isolated stages in $[0.90,1.10]$ & \FmCThreeA, \FmCThreeB, \FmCThreeC{} of 3 & shares interpretable \\
E119 C4 & M2L share at the best depth: max $\ge0.50$, min $\le0.35$ & \FmCFourA, \FmCFourB, \FmCFourC{} of 3 & \FmShareLo--\FmShareHi \\
E119 C5 & whole-FMM gain, geometric mean: $K=48$ $[1.25,1.75]$, 85 $[1.20,1.70]$, 173 $[1.05,1.50]$ & \FmCFiveA, \FmCFiveB, \FmCFiveC{} of 3 & \FmGmA, \FmGmB, \FmGmC \\
E119 C6 & predicted best depth agrees on $\ge5$ of 6 sizes & \FmCSixA, \FmCSixB, \FmCSixC{} of 3 & not an independent test of the depth rule \\\bottomrule
\end{tabular}
\end{table*}

\begin{table*}[t]\centering\small
\caption{Preconditions and scored predictions (continued): integer emulation (\cref{sec:ozaki}) and the inserted-chain test E132 (\cref{app:k173}), one GH200 outside the cluster, $K=173$ unless stated.}\label{tab:ledgerint}
\setlength{\tabcolsep}{3pt}\begin{tabular}{lp{5.6cm}p{3.5cm}p{3.7cm}}\toprule
ID & Criterion or prediction & Outcome & Note \\\midrule
E133 D1 & cuBLASLt INT8 GEMM, stacked operator, level 6: rate in $[1.38,1.68]$\,POPS, exact & \OaPops, exact & pass \\
E133 D2 & projected DMMA / residue sum $\ge1.3$: write the kernel & \OaRlo--\OaRhi & go \\
E133 D3 & projected band intersects E129 P1's $[1.6,2.5]$ & \OaDthree; lower end \OaRlo{} below 1.6 & \\
E133 D4 & DMMA drift within the job $>5\%$ (flag only) & \OaDrift & \OaDfour \\
E129 P1 & DMMA / residue sum at the FMM's accuracy, 262{,}144 boxes, in $[1.6,2.5]$ & \OzEoneRatio & pass, at the edge; one run \\
E129 P2 & moduli needed: $G^*=10$ or 11 & \OzGstar & fail (low) \\
E129 P3 & GEMM share of the sum in $[0.55,0.70]$ & \OzEoneGemmShare & fail (high) \\
E129 P4 & DMMA / residue sum at DGEMM level ($G=15$) in $[0.95,1.6]$ & \OzEoneDgemm & pass \\
E129 P5 & $K=48$, levels 4, 5: DMMA / residue sum ($G=7$) in $[0.6,1.1]$ & \OzKfourEightFour, \OzKfourEightFive & fail (residue faster) \\
E129 I & GPU against CPU emulation; gross-error gate & max $\OzIImax$; pass & \\
E130 H1 & cuBLASLt FP8 GEMM accumulates inexactly on GH200 & \OzUthreeBad/24{,}576 outputs wrong & supported; $K=173$, 85 probes did not run \\
E130 P1 & $K=173$ all-32 FP8 probe produces a mismatch & no output; 3/9 planned probes ran, all at $K=48$ & unscoreable \\
E130 P2 & FP8 residue M2L ($G=16$) differs from DGEMM by $\ge10^{-7}$ at both levels & $\OzUthreeFpErrFive$, $\OzUthreeFpErr$ & pass \\
E131 V1--V3 & reference hashes reproduced; all arms present; drift in $[0.98,1.02]$ & pass; pass; \OzDrift & \\
E131 P1 & 262{,}144 boxes, five rounds: median DMMA / residue ($G=9$) in $[2.42,2.58]$ & \OzRsix{} (\OzRsixLo--\OzRsixHi) & pass \\
E131 P2 & 32{,}768 boxes: the same in $[1.77,1.96]$ & \OzRfive{} (\OzRfiveLo--\OzRfiveHi) & pass \\
E131 gate & GEMMul8 at $N=15$ within $10^{-11}$ of DGEMM & $\OzGsFifteenErr$ & pass \\
E131 P3 & GEMMul8 (one call per level) at the residue sum's accuracy / residue sum $\ge\OzPthreeGate$ & \OzGsNineOverRi & fail \\
E132 P1--P3 & inserted chains before the end barrier (\cref{app:k173}): IMAD cost replicates E117; LOP3/IMAD cost ratio, normalised by own latency, $\le0.5$ (shared pipe) or in $[0.75,1.33]$ (no type effect) & void (gate) & build gate failed: every inserted chain raised spills over the base (48/52 to 56/56 bytes) and changed 28--40 other instructions (limit 6); not timed \\\bottomrule
\end{tabular}
\end{table*}

\begin{table*}[t]\centering\small
\caption{E126-H1: FP32-class M2L against DMMA on one GH200 outside the cluster, three repeats in one session. Outcomes are ranges over the repeats; each repeat has its own band from its measured rates. ``Enough'': FMM potential error $\le1.1\times$ DMMA's in the same run. \code{tc3}: 3$\times$TF32, tensor-core products summed outside the core; \code{tc3w8}: the same with 8 warps; \code{tc3n}: all three products summed inside; \code{tc1}: one TF32 product; \code{sfma}: FP32 FFMA. Holds: 3/3 repeats pass; partly: 2/3. $K=173$ (Q3 only) uses a rank-173 operator regenerated on that host by the same generator, not byte-identical to the frozen E119 file (amended before the run). The three-node batch (E126-F1) has not run.}\label{tab:ledgerfp}
\setlength{\tabcolsep}{3pt}\begin{tabular}{lp{5.3cm}p{3.9cm}p{3.6cm}}\toprule
ID & Criterion or prediction & Outcome & Note \\\midrule
Q1 & \code{tc3}, \code{tc3w8} enough at $K=48$, 85, $L=4$--6 & \FpQOne\x{} DMMA's error & holds, \FpQOnePass \\
Q2 & \code{sfma} enough at the same cells & \FpQTwo\x & holds, \FpQTwoPass \\
Q3 & negative controls not enough: \code{tc1} at $K=48$, 85; \code{tc3n} at $K=85$; all five FP32 arms at $K=173$ & \FpQThreeAsPred{} cells as predicted in each repeat & fails, \FpQThreePass: \code{tc3n} at $K=85$, $L=4$ was enough (\FpQThreeMiss\x; $L=5$, 6: \FpQThreeTcnEightFive\x); $K=173$: all $\ge\FpQThreeOneSevenThreeLo\times$ \\
Q4 & rate per clock: TF32/DMMA in $[3.5,4.5]$, FFMA/DMMA in $[0.95,1.05]$ & \FpQFourT; \FpQFourF & fails, \FpQFourPass{} (TF32 high) \\
Q5 & isolated \code{tc3} cycle ratio to DMMA in band, $l=5$, 6 & $K=48$: \FpQFiveFortyEight{} in \FpQFiveFortyEightBand; $K=85$: \FpQFiveEightyFive, band \FpQFiveEightyFiveBand & fails, \FpQFivePass{} ($K=85$ high) \\
Q6 & whole-FMM gain $T(\text{DMMA})/T(\text{\code{tc3}})$ in band, four configurations & $K=48$: \FpQSixFortyEightSix{} in \FpQSixFortyEightSixBand, \FpQSixFortyEightFive{} in \FpQSixFortyEightFiveBand; $K=85$: \FpQSixEightyFiveSix, band \FpQSixEightyFiveSixBand; \FpQSixEightyFiveFive, band \FpQSixEightyFiveFiveBand & fails, \FpQSixPass{} ($K=85$ low) \\
Q7 & \code{tc1} cycle ratio in band, $l=5$, 6 & $K=48$: \FpQSevenFortyEight, band \FpQSevenFortyEightBand; $K=85$: \FpQSevenEightyFive{} in \FpQSevenEightyFiveBand & fails, \FpQSevenPass{} ($K=48$ high) \\
Q8 & \code{sfma} cycle ratio in band and $>1$ & $K=48$: \FpQEightFortyEight{} in \FpQEightFortyEightBand; $K=85$: \FpQEightEightyFive{} in \FpQEightEightyFiveBand & holds, \FpQEightPass \\
Q9 & conclusion item: isolated \code{tc3} time / DMMA time $<1$ at $K=48$, 85, $l=5$, 6 & \FpQNineFortyEight; \FpQNineEightyFive & fails, \FpQNinePass: not faster \\
Q10 & round-toward-zero: inside the core all 128 sums below exact, mean $<0$; outside $\le$ 1/4 of that & $\FpQTenIn$, \FpQTenInBelow/128 below; $\FpQTenOut$ & holds, \FpQTenPass \\
Q11 & \code{tc3n} enough at $K=48$, $L=4$--6 (CPU-model margin 1.008 against 1.1) & \FpQEleven\x & holds, \FpQElevenPass \\\bottomrule
\end{tabular}
\end{table*}

\section{Ablations and Diagnostics}\label{app:abl}
This appendix holds the model terms that failed their preregistered tests or were fitted after the fact, the diagnostics of the
failed criteria, and the comparisons with our own DFMA kernels.
Every criterion named here is in the ledger
(Appendix~\ref{app:ledger}) with its frozen form and outcome.

\begin{table}[t]\centering\small\setlength{\tabcolsep}{4pt}
\caption{Derived parameters. $n_b = c\,N_{TW}$ is the number of MMAs per warp between two CTA barriers. Cap: sustained
throughput at 32{,}768 boxes over the padded ceiling, measured; predicted by the barrier form \cref{eq:eff} (fitted on $K=48, 81$; not supported by E25, E26); and by the $N_{TW}$ form
\cref{eq:ntw} (fitted after the fact on the six shapes other than $K=173$ and on E26); final: the measured cap in the final build (E75, three nodes).}\label{tab:params}
\begin{tabular}{rrrrrrrrrr}\toprule
$K$ & $K_P$ & $N_{TW}$ & $W_{PM}$ & $c$ & $n_b$ & cap & barrier & $N_{TW}$ & final \\\midrule
48 & 48 & 6 & 1 & 6 & \NbA & \CapMeasA & \CapPredA & \CapNtwA & \EhbCapA \\
55 & 56 & 7 & 1 & 7 & \NbB & \CapMeasB & \CapPredB & \CapNtwB & \EhbCapB \\
64 & 64 & 8 & 1 & 8 & \NbC & \CapMeasC & \CapPredC & \CapNtwC & \EhbCapC \\
81 & 88 & 11 & 1 & 11 & \NbD & \CapMeasD & \CapPredD & \CapNtwD & \EhbCapD \\
85 & 88 & 11 & 1 & 11 & \NbE & \CapMeasE & \CapPredE & \CapNtwE & \EhbCapE \\
125 & 128 & 8 & 2 & 8 & \NbF & \CapMeasF & \CapPredF & \CapNtwF & \EhbCapF \\
173 & 176 & 11 & 2 & 2 & \NbG & \CapMeasG & \CapPredG & \CapNtwG & \EhbCapG \\\bottomrule
\end{tabular}
\end{table}

\subsection{Efficiency forms}\label{app:abl-eff}
Write the useful throughput as
\begin{equation}
P = P_{\mathrm{DMMA}}\cdot\Big(\frac{K}{K_P}\Big)^2\cdot\eta_{\mathrm{wave}}\cdot\eta_\infty\,\frac{n_b}{n_b+b_0}.\label{eq:eff}
\end{equation}
The padding factor is exact for the arithmetic, but the time is not exactly a function of $K_P$: $K=85$ reaches a
\CapKeightyfiveVsEightyone\% lower cap than $K=81$ at the same $K_P$. The wave factor is $n_{\mathrm{CTA}}/(132\lceil n_{\mathrm{CTA}}/132\rceil)=\WaveEff$ for all shapes
(128 or 256 CTAs).
The last factor was meant to model a fixed bubble of $b_0$ MMA-equivalents per barrier and a residual issue efficiency
$\eta_\infty$; E25 and E26 below find no gain where the barrier reading predicts one.
Fitting the two constants on $K=48$ and $K=81$ gives $b_0=\FitBzero$ and $\eta_\infty=\FitEinf$.
Of the five other shapes, \HeldWithin{} are within \HeldMaxAbs\% (errors \CapErrXB, \CapErrXC, \CapErrXE{} and \CapErrXF\%).
This
test is weaker than it looks: $K=85$ has the same $K_P$ and $n_b$ as the fitted $K=81$, so only $K=55$, 64 and 125 test the
barrier term.
The model misses $K=173$ by \CapErrXG\%: with $c=2$ it predicts a larger barrier cost than the kernel pays, so the
bubble is not a constant per barrier in that regime.
The profiler (E14, ncu) shows both stall types, but not monotonically.
Barrier stalls are \StallBarA, \StallBarB, \StallBarC, \StallBarD, \StallBarF{} and \StallBarG{} cycles per issued instruction for
$K_P=48,\dots,176$ ($n_b=36,49,64,121,64,22$); long-scoreboard stalls, the wait for the A fragment from L2, are \StallLsA,
\StallLsB, \StallLsC, \StallLsD, \StallLsF{} and \StallLsG.
Both are lowest at $K_P=88$, where the largest stall is the tensor pipe
itself (\StallMathD{} cycles).

\paragraph{Testing the barrier mechanism (E25, E26).} The barrier term proposes a change: chunks that span two whole operators
double $n_b$ at the same $N_{TW}$; this fits the shared-memory budget for $K_P\le64$, and the term predicts speed-ups of \ETvPredA,
\ETvPredB{} and \ETvPredC{} for $K=48,55,64$.
We preregistered this (E25, \nodesref{\ETvNodes}, no pilot).
The measured speed-ups are
\ETvSpLo--\ETvSpHi{} (medians \ETvMedA, \ETvMedB, \ETvMedC; \ETvvOne, \ETvvTwo).
A cost per barrier is not supported (E25's intervention also changed other things we have not separated; removing all barriers later does speed the kernel up, E96, and E97 suggests that the cost grows less than linearly with their number, its rule inconclusive): the fit
of \cref{eq:eff} over the seven shapes came from a variable that moves together with $n_b$ in every original tiling, most likely
$N_{TW}$, the number of MMAs that share each A-fragment load from L2; the long-scoreboard stalls, the wait for that load, fall as $N_{TW}$
grows. (A later test, E92, shows that this change also doubles the operator bytes each MMA copies into shared memory, so E26 does not separate the two.)
\Cref{eq:eff} therefore describes the measured shapes but not why; its proposed ragged chunking for $K_P=176$ is withdrawn.
To separate the two, we preregistered a discriminating test (E26, \nodesref{\ETsNodes}, no pilot): halve $N_{TW}$ (W$_{PM}=2$, twice the
CTAs) while two operators per chunk keep $n_b$ unchanged, at $K=48$ and 64. A barrier mechanism predicts no change; the
$N_{TW}$ mechanism a slowdown of at least 5\%. The kernel ran at \ETsRatioLo--\ETsRatioHi\x{} the original speed on every node
(\ETsVerdict). Halving $N_{TW}$ this way also doubles how often each CTA streams $C_v$ into shared memory, so E26 does not separate
A-fragment reuse from that cost; both are amortised over the MMAs of a warp. After the fact we replaced the last factor of
\cref{eq:eff} by
\begin{equation}
\eta = \eta_\infty\,\frac{N_{TW}}{N_{TW}+a},\label{eq:ntw}
\end{equation}
a fixed overhead of $a$ MMA-equivalents per k-step. Fitted on the six shapes other than $K=173$ and both E26 points, $a=\ETsA$ and
$\eta_\infty=\ETsEinf$ (within \ETsMaxErr\%; recomputed, \ETsMaxErrNow\%); $\eta_\infty$ slightly above 1 means that the padded sustained ceiling we normalise by is
not a hard bound for these shapes. The form misses $K=173$ by \CapNtwMissG\%; its operands do not fall out of L2 (E39, E43; see the limitations) (\cref{tab:params}).
We then tested it prospectively (E27, \nodesref{\ESvNodes}, preregistered, no pilot) at operand reuse no fit had used: $N_{TW}=2$ at
$K=64$ and $N_{TW}=2,1$ at $K=48$, predicted at \ESvPredCTwo, \ESvPredATwo{} and \ESvPredAOne{} of the original tiling's speed,
measured \ESvMeasCTwo, \ESvMeasATwo{} and \ESvMeasAOne{} (medians; largest per-node difference \ESvNodeGap; \ESvvOne). The test is
small. The predictions are ratios, so $\eta_\infty$ cancels and only $a$ is tested; the three points use two shapes of the fit; all
three measured ratios lie below the predictions; and the refuted barrier form, which predicts \ESvBarCTwo, \ESvBarATwo{} and
\ESvBarAOne, would have passed the same 0.06 tolerance at \ESvBarPass{} of the 3 points, failing only at $K=64$. The original
$K=48$ and $K=64$ tilings spill 60\,B and 44\,B of registers and the variants none; without that difference the original would be
faster and the ratios lower, widening the gap to the prediction. What separates the two mechanisms is therefore E25 and E26;
E27 shows that the $N_{TW}$ form extrapolates to $N_{TW}=1,2$ at these two shapes.

\paragraph{Open issues of the ablated forms.} E25 and E26 refuted the barrier mechanism, although removing barriers gave a
2--17\% speed-up (E96).
The replacement $N_{TW}$ fit is post hoc.
E27 tested only $a$ on three tilings of two fitted shapes; the
earlier model would also have passed \ESvBarPass{} of the three points.
At $K=173$ the final $N_{TW}$ fit misses by \EhbMiss\%
(Appendix~\ref{app:k173}).
Code generation explains part of the original larger miss (E76, E103; control unconfirmed).
Removing
chunk copies and barriers closes the gap to $K=81$ (E91, E96, E98).
Copies cost about 5\% per 32 bytes per MMA (E92, E93), with
extra barrier cost (E96).
Timestamps perturb code generation at the register cap (E99--E118); ablation effects shift by 1--4
points.
E116 and E118 each profiled stalls on one node.

\subsection{Effective L2 capacity of the reuse model}\label{app:abl-cap}
This subsection expands \cref{sec:reuse}.
With one capacity, $C=40$\,MB, chosen after seeing the data and below the 60\,MiB L2, the model gives \TrafModelOA, \TrafModelOB, \TrafModelOC, \TrafModelOD, \TrafModelOF{} and \TrafModelOG\,GB
for $K_P=48,\dots,176$, against \TrafPilotOA, \TrafPilotOB, \TrafPilotOC, \TrafPilotOD, \TrafPilotOF{} and \TrafPilotOG\,GB
measured with ncu in a pilot: within a factor of 1.5, with $K_P=88$ and 128 in swapped order.
This comparison was made after the
fact.
A later preregistered test with streaming multigrid operators on the same GPU (a spacer of $x$\,MB between consecutive
operators, three nodes) measured where they switch from L2 to HBM: median \EtoC\,MB over three operators (within 8\,MB of each other,
but systematically ordered), \EtoFrac\% of the L2, with a gradual switch that begins at \EtoOnsetLo--\EtoOnsetHi\,MB; it refuted
$C=40$\,MB for those operators.
After the fact we re-ran the partial-wave version of this model (the one used for 2{,}097{,}152 boxes)
against the E17 read-traffic measurements: with $C=\EtoC$\,MB its parity-order predictions do not change, while the original order's traffic for $K_P=88$
and 176 drops to \EtoMtwoOzeroD{} and \EtoMtwoOzeroG\,GB, against \EtoMtwoMeasD{} and 70.4\,GB measured (median at $K_P=176$; the three-node mean is \EtoMtwoMeasG\,GB).
With 40\,MB the predictions are
\EtoMtwoOzeroFortyD{} and \EtoMtwoOzeroFortyG.
That model already misses the original order at $K_P=48$, 64 and 128, where $C$ does
not matter, so this neither supports nor rules out a smaller effective capacity for the M2L kernel (the direct measurement below does); removing a class's operators from
$C$ breaks $K_P=176$.
We then measured the M2L kernel's own switch (E83, exploratory, one node\ifnodenames\fi): lists that cycle round-robin
through $n$ parity slabs make the working set $nS$, and DRAM reads give the miss fraction; at four shapes it crosses one half at
\EltCLo--\EltCHi\,MB, as E31 found for the multigrid operators, so 40\,MB was too small.
Carried to $W_{PM}=2$ with the share of a
slab one wave reads ($132/256$), the same curve predicted $K=125$ and 173 within \EltDev{} in miss fraction (E84, preregistered, \nodesref{\EltNodes};
\EltvOne), and the whole-slab reading failed at every discriminating point (\EltvTwo). At $K=173$, $n=3$ and 4 read up to 1.6\% and 1.4--3.3\% more than a full miss of $M$;
one DRAM read of each operator per wave accounts for 1.1\% of that (after the fact).
Enforcing lockstep between waves (the persistent kernel
of E24) leaves $m=1.009$--1.011 on three new nodes, the operator share, but it removes only 0.1--0.5 points, since the unforced excess was itself
only 1.1--1.5\% there; the preregistered criterion that lockstep removes at least 0.3 points held on one node of three (E102, after a single-node
pilot, E101).
So the excess is mostly the operator reads, and the rest is small and varies between nodes.

\subsection{Why the E17 control failed (exploratory, after the fact)}\label{app:abl-e17}
Before profiling we wrote down one hypothesis: fewer accesses across GH200's two L2 partitions.
A profile at 32{,}768 boxes
(ncu, base clocks, one node) rules it out: for $K\le64$ the cross-partition sectors are unchanged (\DgFabSmallLo--\DgFabSmallHi\x).
What changes is L1 reuse.
In the parity order, 60\% of consecutive pairs within a group differ by $+2$ in $x$.
A warp's 16 targets are consecutive in $x$
of the class grid, so 15 of its 16 source rows were read for the previous vector; at 32{,}768 boxes a warp spans a whole periodic
row, and all 16 were.
For $K\le64$ the L1 hit
rate rises from \DgLoneOSmallLo--\DgLoneOSmallHi\% to \DgLonePSmallLo--\DgLonePSmallHi\%, L2 sectors fall to
\DgLtwoSmallLo--\DgLtwoSmallHi\x, and long-scoreboard stalls from \DgLsOSmallLo--\DgLsOSmallHi{} to \DgLsPSmallLo--\DgLsPSmallHi{}
cycles per issue.
For $K_P\ge88$ the effect is smaller: L2 sectors fall only to \DgLtwoLargeLo--\DgLtwoLargeHi\x.
At $K_P=88$ the shared-memory
carve-out (124\,KB) leaves little L1 (hit rate 2--5\%); for $K_P=128$ and 176 we have no explanation.
Under ncu's fixed clocks the time changes by at most
\DgTimeSmallHi\x, less than the \ESRfiveSmallLo--\ESRfiveSmallHi\x{} measured at free clocks, and the in-kernel clock is \ESDclkFiveLo{} to
\ESDclkFiveHi\,MHz (\EtcCfiveLo--\EtcCfiveHi\%) higher with the parity order, at \EtcPfiveLo--\EtcPfiveHi{} per clock (E123; unconfirmed by rule, \EtcQtwoMiss{} on one node against $\ge0.98$). The reuse model of \cref{sec:reuse} should therefore have an L1 term
next to its L2 term.

\subsection{Traffic at \texorpdfstring{$W_{PM}=2$}{WPM=2} in E18 (Q1)}\label{app:abl-q1}
\emph{Q1, traffic at 2{,}097{,}152 boxes: \EEivOne.} The original-order traffic is \EEiQoneOrigLo--\EEiQoneOrigHi\x{} the model, inside its band.
For $K_P\le88$ the
parity-order traffic is \EEiFitSmallLo--\EEiFitSmallHi\x{} the model ($K_P=88$ passes by 0.01); for $W_{PM}=2$ ($K_P=128,176$) it is
\EEiFitLargeLo--\EEiFitLargeHi\x, up to \EEiDramPGHi\,GB against \EEiModelPG\,GB predicted.
After the fact we checked that
changing the capacity or charging the operator stream to the LRU does not move the model's number; \cref{sec:e22} tests the
remaining assumption, that a wave's CTAs move through the list in lockstep.

\subsection{Why the traffic model fails at $W_{PM}=2$ (E22)}\label{sec:e22}
We preregistered a diagnostic (E22, one node, no pilot).
The DMMA kernel records the time at which each CTA starts each
interaction vector; from these traces we count, at 1{,}000 instants, how many parity slabs the running CTAs are reading.
Lockstep waves would read one or two.
The frozen criteria were at most 2.5 slabs for 262{,}144 boxes at $K_P=88$, where the
model held, and at least 3.5 for 2{,}097{,}152 boxes at $K_P=176$, where it failed most.
\begin{itemize}
\item \emph{D1: \TtwvOne}, \TtwActSixD{} slabs at 262{,}144 boxes, $K_P=88$; \emph{D2: \TtwvTwo}, \TtwActSevenG{} slabs at
2{,}097{,}152 boxes, $K_P=176$.
The lockstep explanation is supported.
\item The other configurations: \TtwActSixG{} slabs at 262{,}144 boxes, $K_P=176$ (near lockstep by D1's standard, although the
model missed this case in E17), and \TtwActSevenD{} ($K_P=88$) and \TtwActSevenF{} ($K_P=128$) at 2{,}097{,}152 boxes; the original order
reads \TtwActSevenGo.
For $K_P=176$ the spread of CTAs within a class grows from \TtwSprSixG{} parity groups at 262{,}144 boxes to
\TtwSprSevenG{} at 2{,}097{,}152 boxes, consistent with desynchronisation accumulating over waves.
\end{itemize}
After the fact we replayed the measured traces through the same LRU at row granularity, so that the model no longer assumes
lockstep, and let the operators compete for the same capacity.
With $C=30$\,MB the replay predicts the traffic of the three
configurations with $K_P\le88$ or 262{,}144 boxes within \RepThirtySmallLo--\RepThirtySmallHi\x, but still underestimates
$K_P=128$ by \RepThirtySevenF\x{} and $K_P=176$ by \RepThirtySevenG\x{} at 2{,}097{,}152 boxes ($C=40$\,MB: \RepFortySevenF{} and
\RepFortySevenG).
The replay thus explains part of the miss but not all of it.
Since the unchanged model holds once lockstep is enforced (E24),
the remaining gap is more likely a limitation of the replay, which orders accesses only by vector start times, than of the
LRU assumption.

\subsection{Enforcing the model's assumption (E24)}\label{sec:e24}
If desynchronisation is what breaks the model, enforcing lockstep should make the model's frozen numbers hold.
We
preregistered this (E24, \nodesref{\ETfNodes}, no pilot) with a persistent cooperative variant of the same kernel body: one CTA per SM
takes tiles wave by wave, and all CTAs meet at \code{grid.sync()} after each wave.
The predictions are the reuse model's, unchanged.
\begin{itemize}
\item \emph{G3, lockstep: \ETfvThree.} Active slabs drop to \ETfActPLo--\ETfActPHi{} (normal grid: \ETfActNLo--\ETfActNHi).
\item \emph{G1, traffic within 1.5$\times$ of the model: \ETfvOne.} At 2{,}097{,}152 boxes the measured traffic is
\ETfGSevenLo--\ETfGSevenHi\x{} the prediction for $K_P=176$ (\ETfGSevenPLo--\ETfGSevenPHi\,GB against \ETfGSevenPred; normal grid
\ETfGSevenNLo--\ETfGSevenNHi\,GB) and \ETfFSevenLo\x{} for $K_P=128$; for $K_P=88$ it rises to \ETfDSevenLo--\ETfDSevenHi\x, an
anomaly we cannot explain.
\item \emph{G2, throughput within $[0.97,1.10]$ of the normal grid: \ETfvTwo.} The wave barriers cost $K=81$ and 85 up to
\ETfRatioMidLo\x; across shapes the ratio is \ETfRatioAllLo--\ETfRatioAllHi.
\item \emph{G4, correctness: \ETfvFour.}
\end{itemize}
With its assumption enforced, the reuse model predicts the traffic of the two shapes it had missed at 2{,}097{,}152 boxes to
within 10\%; at 262{,}144 boxes $K_P=176$ comes to \ETfGSixLo--\ETfGSixHi\x, and $K_P=88$ moves away from the model at both levels
(\ETfDSixLo--\ETfDSevenHi\x).
Cutting the $K_P=176$ traffic \ETfFoldLo--\ETfFoldHi-fold does
not raise throughput, and G2 failed: the kernel's tensor pipe is \NcuSixTensorLo--\NcuSixTensorHi\% busy at these levels in a profiled
pilot, and the wave barriers add idle time.
Enforced lockstep is therefore a test of the model rather than a better schedule.

\subsection{Our First Confirmation Timed Bursts; Sustained Throughput Is Lower}\label{sec:burst}
E14, our first confirmation, timed 15 launches per variant; for the mid-sized shapes one loop lasted
\BurstLoopMsMidLo--\BurstLoopMsMidHi\,ms (one run).
In burst timing the kernel ran at \BurstXpkLo--\BurstXpkHi\x{} the vector peak,
\BurstXpkMidLo--\BurstXpkMidHi\x{} at $K=64,81,85$, and all E14 criteria passed.
With loops of at least 300\,ms, E16 measured
\BurstSusOverBurstLo--\BurstSusOverBurstHi\x{} the E14 medians: \SusOverBurstC, \SusOverBurstD, \SusOverBurstE{} at $K=64,81,85$.
The node sets differ; in an unscored E16 pilot on a third node, a \PilotShortWinC\,ms loop at $K=64$ gave \PilotShortC\,TFLOP/s
against \DmmaFiveCMed{} for the 300\,ms loops.
We attribute the difference to loop length, as an observation.
The sustained
loops ran at \PbClkFiveLo--\PbClkFiveHi\,MHz (in-kernel, E122), below the 1.98\,GHz maximum, consistent with a lower clock in long loops (E14's burst clocks were not read).

Applied after the fact to the sustained data, the frozen E14 thresholds give: C2a ($\ge1.00$\x{} peak) \PhCtwoa, holds; C2b
($\ge1.25$\x{} at $K=64,81,85$) \PhCtwobC, \PhCtwobD, \PhCtwobEx, fails on all three; C3 ($\ge2.0$\x{} cuBLAS) \PhCthree, holds;
C4 ($\ge2.4$\x{} \code{dfma}/\code{dfma8}) \PhCfourTwo, holds, but \PhCfourEx{} with \code{dfmas}, which E14 did not have; C5
($\ge0.70$ of the padded ceiling, with E14's start-of-job DMMA peak) \PhCfiveFrozen, holds.
E14's verdicts stand as scored; we
quote sustained numbers and label E14's as burst.
A 5-launch microbenchmark peak is also a short loop: one E14 DFMA peak, 33.56,
exceeds $132\cdot1.98\,\mathrm{GHz}\cdot128$\,FLOP.

\subsection{Our DFMA Kernels Stay Below Half the Vector Peak, So We Compare with the Peak}\label{sec:dfma}\label{app:abl-dfma}
The best of our three DFMA kernels reaches \BoneFiveLo--\BoneFiveHi{} of the vector peak (sustained).
E14's profile explains
\code{dfma} and \code{dfma8}.
Each warp reads $M$ with 128-bit global loads that have 4 distinct addresses per instruction
(\NcuLdgSecLo--\NcuLdgSecHi{} sectors per request), and each costs \NcuLdgWfLo--\NcuLdgWfHi{} L1 wavefronts, against
\NcuLdsWfLo--\NcuLdsWfHi{} for the broadcast shared loads of $C_v$. L1 is \NcuDfmaLoneLo--\NcuDfmaLoneHi\% busy and the FP64 pipe
\NcuDfmaFpLo--\NcuDfmaFpHi\%. \code{dfmas} stages $M$ in shared memory and lowers L1 to \NcuDfmasLoneLo--\NcuDfmasLoneHi\%, but
its FP64 pipe stays at \NcuDfmasFpLo--\NcuDfmasFpHi\% (E15, exploratory).
It uses 190--255 registers (8 warps per SM) and spills
up to 216 bytes; the largest stall is a fixed-latency dependency.
One DMMA instruction does 1024 multiply--adds per warp against
32 for a warp-wide DFMA, which is why the same structure feeds the tensor pipe but starves the FP64 pipe.
A better DFMA kernel
would shrink the ``own DFMA'' ratios; the headline comparisons therefore use the vector peak.

\begin{table}[t]\centering\small
\caption{DMMA over our best own DFMA kernel (best of \code{dfma}, \code{dfma8}, \code{dfmas}), E16, original order, medians over
three nodes.
These ratios depend on the weak DFMA kernels above.}\label{tab:own}
\begin{tabular}{rrrr}\toprule
$K$ & $K_P$ & 32{,}768 boxes & 262{,}144 boxes \\\midrule
48 & 48 & \XownFiveAMed & \XownSixAMed \\
55 & 56 & \XownFiveBMed & \XownSixBMed \\
64 & 64 & \XownFiveCMed & \XownSixCMed \\
81 & 88 & \XownFiveDMed & \XownSixDMed \\
85 & 88 & \XownFiveEMed & \XownSixEMed \\
125 & 128 & \XownFiveFMed & \XownSixFMed \\
173 & 176 & \XownFiveGMed & \XownSixGMed \\\bottomrule
\end{tabular}
\end{table}

Over all shapes and nodes the range at 32{,}768 boxes is \XownFiveLo--\XownFiveHi\x.

\subsection{FP32-class M2L is accurate enough at \texorpdfstring{$K\le85$}{K<=85} but not faster (E126)}\label{app:abl-fp32}
At $K=48$ and 85 the FMM's truncation error ($3.3\times10^{-4}$, $7.7\times10^{-6}$) is far above what FP32 M2L adds.
On one
GH200 outside the cluster, in \FpReps{} repeats (E126-H1, \cref{tab:ledgerfp}), the FMM potential error with 3$\times$TF32 tensor-core
M2L (\code{tc3}) was \FpQOne\x{} DMMA's at levels 4--6, and with FP32 FFMA (\code{sfma}) \FpQTwo\x, within the preregistered
1.1\x{} (Q1, Q2 hold).
The preregistered conclusion item fails: the isolated 3$\times$TF32 kernel took \FpQNineFortyEight\x{} DMMA's
time at $K=48$ and \FpQNineEightyFive\x{} at $K=85$ (levels 5--6), where the preregistration predicted a ratio below 1 (Q9,
\FpQNinePass).
In the whole FMM, DMMA's time over 3$\times$TF32's was \FpQSixFortyEightSix{} and \FpQSixFortyEightFive{} at $K=48$
and \FpQSixEightyFiveSix{} and \FpQSixEightyFiveFive{} at $K=85$, below 1 in all four configurations (Q6 fails at $K=85$, where its
bands lie above 1).
One TF32 product (\code{tc1}) took \FpQSevenTimeFortyEight\x{} and
\FpQSevenTimeEightyFive\x{} DMMA's time but is not accurate enough; FFMA took \FpQEightFortyEightLo--\FpQEightEightyFiveHi\x{}
DMMA's cycles (Q8 holds).
Six of eleven criteria fail (Q3--Q7, Q9).
After the fact: the TF32 microbenchmark reached
\FpQFourT\x{} the DMMA rate per clock, above the predicted 3.5--4.5 (Q4), yet the 3$\times$TF32 kernel ran at \FpPhGhzTc~GHz against
DMMA's \FpPhGhzDmma~GHz (\posthoc).
At $K=48$ the 3$\times$TF32 cycle ratio is inside its band and the lower clock removes the gain; at
$K=85$ the kernel also needs more cycles than DMMA (\FpQFiveEightyFive).
The preregistered three-node batch has not run.
The single-host limits of E126-H1: the three repeats share the host's temperature, page cache and clock state, so they are not
independent replications; the preregistered three-node batch (E126-F1) is queued and will be reported separately.
The $K=173$
operator file is a substitute with a different hash from the frozen one, entering only the $K=173$ negative controls and
report-only timings.
The compiler (CUDA 13.2) and driver (595) differ from the frozen environment (13.0, 580).
We checked for
other GPU processes at each run's start and end, not during it.

\section{The \texorpdfstring{$K=173$}{K=173} Miss Is a Copy and Barrier Cost That Our Instruments Could Not Split}\label{app:k173}
Both efficiency forms have two fitted constants and miss $K=173$; in the original build the $N_{TW}$ form misses it by
\CapNtwMissG\% in throughput (about \MissTime\% in time), in the final build by \EhbMiss\% (\EhbMissTime\%; E75, below). Its operators (78\,MB) exceed L2 and its expansions $M$ (46\,MB) sit at the
onset of the L2 switch, and exploratory runs at $K=48$ that gave every CTA private copies of both slowed the kernel by about
\EseBoth\%. We therefore preregistered that if $K=173$'s operands already missed L2, private copies would barely slow it (E39, \nodesref{\EsnNodes}); they slowed it by \EsnOneBothLo--\EsnOneBothHi\% (\EsnvTwo; $K=48$: \EsnFortyBothLo--\EsnFortyBothHi\%). The copies also
add footprint and HBM demand (about 33\,GB at $K=173$), so the two shapes are not treated equally, but $K=173$ clearly still gains
from sharing its operands in L2, and ncu agrees: its L2 read hit rate is \EftLtwoG--\EftLtwoGb\% over two launches (\EftLtwoD--\EftLtwoDb\%
at $K=81$) at about 63\,GB/s from DRAM.
Per cycle its DMMA pipe is active \EftActG\% of the time against \EftActD\% at $K=81$ (ratio
\EftActRatio, cap ratio 0.80; ncu at base clocks); the L1 hit rate of its $M$ loads is higher (\EftLoneG{} against \EftLoneD\%) and register spills are similar (52 against 40\,B), so neither explains the idle pipe. The two-step chunk was a lead: forcing
$c=2$ on $K=125$ ($W_{PM}=2$ as for $K=173$, but $N_{TW}=8$) costs \EffTwo\% in time on one node, at our pre-set threshold and about
half of $K=173$'s \MissTime\%.
Against it, $K=173$ is about half as sensitive to going from $c=2$ to $c=1$ as $K=125$ and $K=64$
(\EfoOneSevenThree\% against \SensOneTwoFive{} and \SensSixFour\%).
Partial chunks cost 0--15\% at $K=48$, 64 and a probe $K_P=80$
(at $K=64$ 10--13\% on three nodes, $c=4$ slightly more than $c=2$), and shared-memory bank conflicts, a deeper (triple-buffered)
operator prefetch and a single barrier per chunk do not remove that cost or change $K=173$'s time at $c=2$ (E48, E53 and E54, exploratory, one node
each; their profiles and run records are kept internally and are not in the supplementary archives).
Register spills do not explain it either: at $K=64$ the $c=2$ kernel does not spill yet costs 10\%, and the fastest, $c=8$,
spills; spills could at most account for $c=4$ costing slightly more than $c=2$.
Instruction counts pointed to a further cause, which we then tested:
at $K=64$ the $c=2$ kernel executes the same DMMAs as $c=8$ but about three times the integer address arithmetic (IMAD, LOP3,
LEA, shifts), recomputed in every chunk (ncu, exploratory).
Hoisting the source-box arithmetic out of the chunk loop made $K=64$ with $c=4$ 3--6\% faster but added register spills where there
were none and then lost (exploratory); for $K=173$ we preregistered a speed-up of at least 3\% (E60, \nodesref{\EsxtNodes}) and measured
\EsxtLo--\EsxtHi\% (\EsxtvOne; correctness \EsxtvTwo). Also passing the grid's $y$ index as a constant and unrolling the copy loop remove more of the per-chunk instructions: we
preregistered (E65) a speed-up of $K=173$ of at least 5\% and measured \EsfLo--\EsfHi\% (\EsfvOne), while the cost of $c=2$ at $K=64$
fell from about 12\% to \EsfKLo--\EsfKHi\% (\EsfvTwo).
The integer work recomputed in every chunk is therefore a real and recoverable
part of short-chunk cost and of $K=173$'s miss.
We then re-measured all seven tilings in the build with both changes and refitted \cref{eq:ntw} on the six
other shapes (E75, preregistered, \nodesref{\EhbNodes}; no E26 points): their caps moved by at most \EhbMaxCapShift\%, the refit is within \EhbMaxResid\%
($a=\EhbA$, $\eta_\infty=\EhbEinf$), and $K=173$ reaches a cap of \EhbCapG{}, a miss of \EhbMiss\% (\EhbMissNLo--\EhbMissNHi\% per node, about
\EhbMissTime\% in time), inside the preregistered $-11$ to $-2$\%. Not all of the rise from 0.60 is the two changes: in E65's own runs the
original build already reaches \EhbOrigCapGLo--\EhbOrigCapGHi{} at $K=173$.
On one node (E76\ifnodenames\fi, exploratory; the E16 binary timed once per shape) the E16 binary is \EcgG\%
slower than the later original build at $K=173$ but within \EcgOtherLo{} to \EcgOtherHi\% at the six other shapes; our $\pm2$\% control at $K=81$
missed, at \EcgD\%, which by our rule downgrades the result.
A preregistered replication with unchanged thresholds on three fresh nodes
(E103, \nodesref{\EcrNodes}; the E16 binary run twice per node) reproduced the $K=173$ gap at \EcrGLo--\EcrGHi\% on all three, against \EcrOtherLo{} to
\EcrOtherHi\% at the other shapes, but the $K=81$ control (\EcrDLo{} to \EcrDHi\%) again missed $\pm2$\% on one node, so the result stays unconfirmed by
our rule; after the fact, the failure looks like a small offset in the E16 binary's favour on most shapes, not a $K=173$ effect.
The E16 kernel has spill stores inside its $K=173$ main loop (three stores, nine loads),
the later one only spill loads.
So about half of the original miss appears to be code generation at the 128-register cap rather than the
algorithm; no variant isolated the spill.
In the final build, forcing $c=2$ at $K=125$ (same $W_{PM}=2$) costs
\EhbCtwoLo--\EhbCtwoHi\% on three nodes, about half of the remaining miss. We then ablated the chunk machinery directly (E91,
preregistered, \nodesref{\EabNodes}; the ablated kernels no longer compute the sum, and their SASS loops at $K=173$ and 81 were unchanged apart from the removed
instructions).
Keeping the copies but sourcing them from L2 changes $K=173$'s time by \EabStrGLo{} to \EabStrGHi\%, so operator streaming from DRAM is not its
specific cost (S1 \EabRef); at $K=81$ the same change moved the time by \EabStrDLo{} to \EabStrDHi\%, more than the $\pm0.5$\% we had allowed (S2 \EabSTwo).
Removing the per-chunk copies recovers \EabAoneGLo--\EabAoneGHi\% at $K=173$ and \EabAoneDLo--\EabAoneDHi\% at $K=81$,
and also removing the barriers \EabAtwoGLo--\EabAtwoGHi\% and \EabAtwoDLo--\EabAtwoDHi\%, far beyond our bound for the cost of $c$ (S3 and S4 failed).
After the fact the copy
cost scales with the operator bytes copied into shared memory per MMA, $4K_P/N_{TW}=32\,W_{PM}$ bytes, independent of $c$: 64 at $K=173$, 32 at
$K=81$.
We preregistered that a second, unused copy of every chunk (E92, \nodesref{\EcbNodes}) slows $K=81$ by about 5\% and $K=173$ by about 10\%;
it slowed them by \EcbDLo--\EcbDHi\% and \EcbGLo--\EcbGHi\% (\EcbvOne, \EcbvTwo; correctness \EcbvThree; at $K=173$ the extra copy also changed
spills and one A-fragment window slightly).
After the fact this law would charge $W_{PM}=2$ about 5 points of $K=173$'s 6--8\% gap to $K=81$;
but $K=125$ ($W_{PM}=2$) reaches the cap of $K=64$ ($W_{PM}=1$) at the same $N_{TW}$ and $c$ (\EhbCapTF{} against \EhbCapTC), so the copy cost alone
does not separate shapes, and such cross-shape shares do not add.
After the fact, the same-node runs give (E98, from the E91 and E96 runs; no rule set): $K=173$'s hardware throughput relative to $K=81$'s is
\EgcZeroLo--\EgcZeroHi{} unchanged (E91, three nodes); with L2-sourced copies \EgcThreeEsLo--\EgcThreeEsHi{} and without their barriers \EgcFourLo--\EgcFourHi{} (E96, three nodes);
\EgcOneLo--\EgcOneHi{} without the per-chunk copies and \EgcTwoLo--\EgcTwoHi{} without copies and barriers (six nodes).
Removing both closes the ratio; the ablated
kernels no longer compute the sum, so this locates the gap in the chunk machinery without showing a mechanism.
It also confounds E26: halving $N_{TW}$ there doubled $W_{PM}$ and with it the
copied bytes, so E26 does not separate operand reuse from operator copying, and \cref{eq:ntw} is a description, not a mechanism.
The copy's cost is consistent with its global-load side: at $K=81$, loading the same bytes
into registers alone costs \EcxLdLo--\EcxLdHi\% and writing them to shared memory alone \EcxStLo--\EcxStHi\%, against \EcxCpLo--\EcxCpHi\% for the copy
(E93, preregistered, \nodesref{\EcxNodes}; the shared-memory-port reading failed, its criteria Y1 and Y2 \EcxvOne{} and \EcxvTwo; the two parts do not add up
to the copy).
The barriers, on the other hand, cost on top of the copies: removing them all while keeping the copies (E96, preregistered, \nodesref{\EbbNodes}) speeds up $K=48$ by \EbbCpALo--\EbbCpAHi\%, $K=64$ by \EbbCpCLo--\EbbCpCHi\% and $K=173$ by \EbbCpGLo--\EbbCpGHi\%, about what removing them saves
without the copies (\EbbNcALo--\EbbNcAHi, \EbbNcCLo--\EbbNcCHi{} and \EbbNcGLo--\EbbNcGHi\%).
We had predicted, from E25, that with the copies present
barriers would cost almost nothing; that failed on every node (\EbbvOne, \EbbvTwo).
In the same runs, with a rule written before we looked at
these columns (E97), the barrier cost grows less than linearly with the barrier count: at $K=48$ three times the barriers ($c=2$ against 6) cost
only \EqaPctLo--\EqaPctHi\% more, at $K=64$ four times the barriers ($c=2$ against 8) \EqbRLo--\EqbRHi{} times as much (the rule, which asked both shapes to agree, was
inconclusive; E97 varies $c$ without the copies; E25 kept them).
So halving the barrier count saves only a few percent, as E25 measured (\ETvMedA, \ETvMedB{} and \ETvMedC), while removing all of
them speeds $K=48$ and 64 up by 8.5--17\%; E25's intervention gave little gain, which does not show that barriers are free.
A direct measurement of the warps' arrival spread at the barrier (E99, exploratory, one node, one launch per configuration; its rule was inconclusive) is consistent with the ratio at
$K=48$ but not at $K=64$, and at $K=48$ it matches the scaling, not the size (the wait is \EskShareFoureight\% of a chunk against a barrier cost of 14--17\%): the mean wait per barrier grows from \EskWfoureightTwo{} to \EskWfoureightSix{} cycles when the chunk triples at $K=48$, which predicts
E97's ratio as \EskPredFoureight{} (\EqaRLo--\EqaRHi{} measured), and from \EskWsixfourTwo{} to \EskWsixfourEight{} cycles when it grows fourfold at $K=64$, which predicts
\EskPredSixfour{} against \EqbRLo--\EqbRHi; at $K=64$ the barrier costs more than the arrival spread alone.
Including the time from the last arrival to barrier release, which also grows with the chunk (\EsyncLatTwo{} to \EsyncLatEight{} cycles at
$K=64$), synchronisation as we measured it accounts for \EsyncShareLo--\EsyncShareHi\% of the time a chunk saves without barriers (E100, exploratory, one node; its rule
was inconclusive).
A preregistered replication on three fresh nodes (E104\ifnodenames\fi) reproduced the shares (\EsrShareLo--\EsrShareHi\%, all within
10 points of E100) and two regularities we had noticed in E100's data: the release latency is flat at \EsrWideLo--\EsrWideHi{} cycles for wide chunks
($K_P/c\ge24$) and \EsrFracLo--\EsrFracHi\% of the chunk period for chunks of width 8.
The same shapes were re-run, so these remain empirical
regularities without a mechanism.
After the fact (E112, offline), the control bits of the timestamped SASS suggest one: right after each barrier the
kernel reloads the timestamp pointer from global memory, and the release timestamp waits for that load, so each measured release latency includes a
memory round trip.
We preregistered that reading the pointers once removes this (E113; run under a written amendment on our two GH200 workstations,
two nodes, CUDA 13.2, whose loop structure matches CUDA 13.0's).
The release latency fell to \EreHLo--\EreHHi{} cycles at every shape, \EreGainLo--\EreGainHi{}
cycles less at $K=81$ and 85 (R3 held on both nodes), while the timestamped build reproduced E104 within 10\% (R2); our bound of 100 cycles for what
remains failed on both (R1).
So the growth of the release latency with the chunk, and the 2\% regularity, are artefacts of the measurement.
We then preregistered that the
remaining 90--140 cycles are the static stalls of the timestamp code plus a constant barrier latency of about 50 cycles (E115, a bare-barrier
microbenchmark with the same block shape); on both nodes the same measure gave 56, 3 and $-16$ cycles for increasing work before the barrier,
so cross-warp clock differences at this scale do not measure the barrier at all, and the remaining cycles are not established as a hardware cost.
After the fact, substituting these latencies into E104's decomposition (across platforms) puts
synchronisation at \EreShareLo--\EreShareHi\% of the saved time at the six shapes and at about \EreExcHi\% for $K=81$ and 85 together instead of more than 100\% (only this combined record survives; without the per-shape inputs neither shape's value can be recomputed).
The decomposition assumes that the post-load barrier releases as slowly as the end barrier; at $K=81$ and 85 it then
exceeds the time saved, by \EpqExLo--\EpqExHi{} cycles (E104).
We preregistered that the end barrier is slow because the last warp drains the chunk's tail, so the
post-load barrier should release within 60 cycles (E105, \nodesref{\EpqNodes}).
It did not: the post-load release took \EpqPostLo--\EpqPostHi{} cycles,
\EpqRatioLo--\EpqRatioHi{} times the end barrier's, and grew with the chunk the same way. The extra timestamp also slowed the chunk by up to \EpqPert\% and shifted an end-barrier release latency by up to \EpqLatShift\%,
failing our perturbation control; by our rule the test is therefore not a verdict.
The reference values exceed the 60-cycle bound at least twofold,
but the post-load release timestamp also waits for a pointer reload (E112), so they may include a memory round trip and do not decide the question.
The same
finding qualifies E100 and E104: their kernels already carry three timestamps per warp and chunk, so the shares above are reproducible but were
measured on a perturbed kernel.
After the fact (E106, offline), averaging the within-node ratios, the per-chunk saving in the timestamped launch is \EcgRatioLo--\EcgRatioHi{} times the whole-kernel saving of an
untimed launch of the same binary (dividing the cross-node mean savings instead gives \EcgRatioLoMeans--\EcgRatioHiMeans; the original analysis program is missing), which mixes dilution by work outside the chunks with any runtime effect; and the untimed saving differs from
E91's build without per-warp timestamps at some shapes: \EcgRunD{} against \EcgCleanD\% at $K=81$, but \EcgRunG{} against \EcgCleanG\% at $K=173$ and \EcgRunOne{} against \EcgCleanOne\% at
$K=64$, $c=1$, where E91's barrier-free kernel spills \EcgSpill{} bytes at the 128-register cap.
We then preregistered that the gap comes from the timestamp code being compiled in
(E107, \nodesref{\EnsNodes}, all three builds on each node): with it, removing the barriers saves \EnsGLo--\EnsGHi{} points more than in E91's build at $K=173$ and
\EnsOneLo--\EnsOneHi{} at $K=64$, $c=1$, on every node; with it compiled out (same spills as E91) the difference at these two shapes is \EnsNGLo{} to \EnsNGHi{} points.
That prediction held on all three nodes, but our equivalence and control bounds
(1.5 and 2 points) failed on two nodes each, so by our rule the hypothesis is not confirmed.
The failures are consistent with noise: the saving, a difference of two timings, varies by up to \EnsNoise{} points between the compiled-out build and E91's, whose SASS we found afterwards to be identical (E108;
at $K=81$ the timestamped build's spills differ, so that control is not clean noise).
We read this as evidence that barrier savings in these kernels depend on code generation as well as on synchronisation, and that the
timestamped experiments (E100, E104, E105) overstate them at $K=173$ (E99's waits come from the same kernel); E91 and E96 carry no per-warp timestamp sites, only the harness's predicated thread-0 timer.
The SASS (E108, offline,
CUDA 13.0) shows two structural differences.
At $K=64$, $c=1$ E91's barrier-free build unrolls the chunk loop eightfold and spills 31 stores and 68
loads inside it, so there E91's saving is the low one.
At $K=173$ the timestamped loop is about a quarter longer and reloads the three timestamp
pointers after every barrier.
We preregistered that the reloads, exposed at the barrier, are the cost (E109, \nodesref{\ErlNodes}): reading the pointers
once into registers left the saving at \ErlHLo--\ErlHHi\% (timestamped \ErlSLo--\ErlSHi, E91 \ErlCLo--\ErlCHi\%), so the reload hypothesis failed
on all three nodes, while the prediction from the SASS that the gap at $K=64$, $c=1$ persists without unrolling held (\ErlOneLo--\ErlOneHi{} points).
Removing one timestamp site at a time (E110, preregistered, second submission after the first was cancelled; same amendment) put \EwsEndLo--\EwsEndHi{} of the timestamp code's cost at $K=173$ on the two end-of-chunk sites and \EwsPostLo--\EwsPostHi{} on the post-load site, the opposite of our prediction; a model in which the cost is proportional to the loop's added instructions (E111, frozen after seeing part of E110's first submission) beat its null only narrowly (median errors \EicModLo--\EicModHi{} against \EicNulLo--\EicNulHi\%) and missed its 1.5\% bound at $K=173$ (errors up to \EicGerrHi\%).
Splitting the end-of-chunk cost once more (E114, preregistered, same two nodes) gave the arrival side \EsdArrLo--\EsdArrHi{} and the release side \EsdRelLo--\EsdRelHi{} of it, roughly halves that add up, as the instruction-count control predicted and against our prediction that the code on the last warp's path to the barrier dominates; at other shapes single-site shares scatter and do not add (\EsdOne{} for the arrival side at $K=64$, $c=1$), another sign that at the 128-register cap unrelated code shifts the schedule.
A last preregistered test (E117, one run per workstation; the historical result table survives at one-decimal precision, without the per-run times, source or binaries) inserted 16 or 64 dependent integer instructions before the end-of-chunk barrier of E91's build: at $K=173$ the barrier build slowed by \EdrAoneLo--\EdrAoneHi\% for 64 (inside our band), but the barrier-free build slowed as much or more (\EdrAtwoLo--\EdrAtwoHi\%) and 16 instructions already cost \EdrSixteenLo--\EdrSixteenHi\%, so the model in which barriers expose each warp's serial path failed on both nodes.
After the fact, where the loop structure is unchanged the 64-instruction cost is roughly the instructions' own cost (64 per warp, about 256 issue or latency cycles per chunk; at $K=173$ 7.4\% predicted against \EdrAoneLo--\EdrAoneHi\% and 8.4\% against \EdrAtwoLo--\EdrAtwoHi\%), and it is larger in percent without barriers only because those chunks are shorter; the largest slowdowns come from barrier-free builds that stop unrolling.
Ordinary inserted code thus costs about the same with and without barriers, whereas the timestamp code costs about 10\% with barriers and 2\% without at $K=173$: E117 sharpens that question rather than answering it.
Single runs on the two workstations also differ by 2--3 points at some shapes, so ablation effects of that size in these kernels should be read with that uncertainty; the larger, preregistered effects above are not affected. 

\paragraph{Sampling instead of timestamps (E116, E118; exploratory, no scored criteria, gates only)} PC stall sampling at $K=173$, $c=2$ avoids the per-warp timestamp sites (E91's build keeps only a predicated thread-0 timer, disabled here). (Our first E116 job profiled nothing, because its kernel-name filter matched no kernel; it gave timing only, and we changed the filter before any stall data existed.) Samples convert to cycles per chunk per warp. E91's build without copies waits \EsaBarrier{} cycles at its two barriers, \EsaBarrierPct\% of a \EsaChunkCone-cycle chunk; removing them saves \EsaSaveLo--\EsaSaveHi\% in plain time (E91, E96) and \EsaSaveSame\% in E118's own plain timing. In cycles the same two builds differ by \EsaReplay{} (\EsaCycBar\%), more than the wait, so we read \EsaBarrier{} cycles as the size of the wait, not as a bound on the saving. Of the \EsaReplay{}-cycle difference, \EsaBarDiff{} are barrier wait and the remaining \EsaReplayRest{} are spread over the MMAs and other code, unexplained. The \EsaCycBar\% above and the \EsaCycOne\% below, and every difference involving a barrier-free build or E109's build, rest on a single profile on one node.

Cycle ratios exceed plain-time ratios.
Launch overhead cannot account for this ($K=48$ bounds it at about \EsaLaunch{} ms), and chunk cycles do not change with the clock under ncu (free against base clocks, within \EsaNoneBase\%).
We therefore suspect lower sustained clocks in the denser builds: elapsed cycles over plain time imply \EsaClkLo--\EsaClkHi{} GHz.
We logged no clock during these runs, replay cycles may differ from warm plain runs, and the tight DMMA loop itself runs at about \EsaTight{} GHz, so density alone does not set it.
For the two barrier builds profiled twice, ncu cycles and ncu milliseconds reproduce across two nodes (within \EsaNodeMs\%), while plain milliseconds differ by \EsaPlainNodeLo--\EsaPlainNodeHi\%, in the direction of each node's peak rate.
We have no repeat profile of the barrier-free builds.

Stall reasons say where warps wait, not what sets the chunk time: reading the timestamp pointers once (E109's build) removes \EsaHGuard{} cycles of long-scoreboard wait on the guards, and with \EsaHInstr{} fewer instructions \EsaHOther{} cycles outside the MMAs, but adds \EsaHDmma{} on the MMAs (one gains \EsaHBig{} cycles of long-scoreboard wait) and \EsaHBar{} of barrier wait: the chunk is \EsaHChunk{} cycles (\EsaHChunkPct\%) longer in the profile, while plain time differs by $-$\EsaHTime\%.
E116's notes named one pattern beforehand, unscored: cost mainly on integer instructions near the timestamps would mean each warp's own serial path.
The data match it (\EsaOneOther{} more cycles outside the MMAs, \EsaOneBar{} fewer of barrier stall), but E117 and E118 led us to drop that reading: ordinary inserted code does not show the barrier-specific cost, and the same code outside the MMAs barely lengthens a barrier-free chunk.

The timestamp code is not cheap without barriers.
In the barrier-free build it spends \EsaTwoOther{} more cycles outside the MMAs, close to the \EsaOneOther{} it spends with barriers, for nearly the same added instructions; but the MMAs then take \EsaTwoDmma{} fewer cycles, nearly all math-pipe wait, and the chunk grows only \EsaTwoChunk{} cycles (\EsaCycTwo\%, against \EsaOneChunk{} cycles and \EsaCycOne\% with barriers).
E118's notes gave this overlap reading before the run, unscored, and the data met it; the barrier alignment and the pipe arithmetic below came afterwards.
\code{m16n8k8} peaks at \EsaRate{} FP64 flops per cycle per SM in a tight loop, about \EsaCyc{} cycles each (a measured rate, not a limit; nominally 8), so 22 MMAs for each of 16 warps need about \EsaRoof{} cycles of pipe time per chunk (\EsaRoofNom{} at the nominal rate).
The barrier-free chunk (\EsaChunkCtwo{} cycles, \EsaColdCtwo{} of them outside the hot loop) is about \EsaRoofOverLo--\EsaRoofOverHi\% above that, with about \EsaQueue{} cycles per warp spent queueing for the pipe, so added code, about a third of it waiting on reloaded pointers, replaces queueing, whereas code next to a barrier runs while the warps are lined up and the pipe may be idle.
This reading does not explain E117's barrier-free slowdown for inserted \code{mad.lo}, measured on the same workstations where the timestamp code is absorbed (E110).
One possibility was that an integer multiply competes with DMMA for a shared resource.
E132 (preregistered) was to test it on one GH200 by replacing the inserted multiplies with logic (LOP3) chains of the same length, but its build gate failed: at the 128-register cap every inserted chain spilled more than the base, so no build was timed.

\subsection{Matched chains and the tail barrier (E134--E138)}\label{app:chains}
On one GH200, E134 matched spills with a common byte permutation and four LOP3s.
Changing the chain opcode preserved the other mnemonics at each length.
With the end barrier, 64 IMADs slowed the kernel by \KchainOneImad\%, above the 4.9--9.9\% replication band (P1 miss).
Without it, IMAD and LOP3 cost \KchainTwoImad\% and \KchainTwoLop\%.
Their slowdown ratio (LOP3/IMAD) normalised by the single-warp cost ratio was \KchainTwoRatio{}, within 0.75--1.33 (P2 null).
The barrier control also fell within that band (LOP3 cost \KchainOneLop\%, ratio \KchainOneRatio{}, P3 hit).
E117's slowdown remains unexplained.

The deliberate timing perturbations passed 0/264 T1 checks in E134 and 0/96 each in E136 and E137.
E135 qualified 0/54 candidates jointly.
E136 (tail off) and E137 (on) timed their first separate
qualifiers against the E134 controls.
E136's single-warp split/serial ratio was \SplitSingleProbe{}.
Serial and split added \SplitSerialCost\% and \SplitDualCost\% to baseline time (retained fraction
\SplitRetained{}). Splitting saved \SplitSavedUs{}~$\mu$s (\SplitSavedPct\%) in E136 and
\BarrierSplitSavedUs{}~$\mu$s (\BarrierSplitSavedPct\%) in E137, which removed \BarrierSplitRemoved\% of
insertion overhead.
Both scored intermediate and favoured splitting in all four rounds.
Their recurrences
and chunk-entry barriers differed.

E138 fixed the recurrence and chunk-entry barrier.
After 0/16 and 0/92 compile-time candidates passed jointly,
a uniform flag controlled only the tail barrier in the same binary for each chain configuration.
With the barrier, splitting saved \TailOnUs{}~$\mu$s (\TailOnPercent\% of serial time, \TailOnRemoved\% of
insertion overhead).
Without it, the corresponding values were \TailOffUs{}~$\mu$s, \TailOffPercent\% and
\TailOffRemoved\%. The within-round on-minus-off medians were $\TailInteractionUs$~$\mu$s,
$\TailInteractionWholePp$ and $\TailInteractionPp$ percentage points.
All four rounds agreed in direction.
Both arms scored intermediate.
All 96/96 primary c2 windows qualified.
Reusing the first operator block
gave 0/192 passing T1 checks across c1 and c2, as expected for this timing ablation.
The accompanying
replay includes \code{evidence/windows/}, the frozen \code{paired.py} and \code{score.py}, and \code{figure1.csv} for the throughput panel.

\section{Stacking Accounts for Part of the Integer-Emulation Gain}\label{app:ozaki}
E133 first measured exact cuBLASLt INT8 GEMM at \OaPops\,POPS for the stacked $K=173$ product with 262{,}144 targets.
It projected a DMMA-to-residue speedup of \OaRlo--\OaRhi\x{} (\OaGemmOnly\x{} for the GEMMs alone), meeting the
preregistered rule to implement the kernel.
The kernel scales operands to integers, stores residues of $M$ in bytes and uses
one INT8 GEMM per modulus with exact INT32 accumulation.

The timings in this appendix use one GH200 outside the cluster (900\,W limit, maximum SM clock 1.98\,GHz, CUDA 13.2; busy samples also recorded lower clocks).
The DMMA reference is
the final parity-ordered build (E75's source).
\Cref{tab:ozaki} reports same-node ratios for E131.
The five-round CV for the level-6 residue arm at
$G=9$ was \OzRiNineCv\%.
We did not apply the $10^{-13}$ check of \cref{sec:method} to the $G=15$ arm.

The moduli counts come from E129's CPU emulation ($K=173$, $n=8$), cell by cell: uniform points keep the first four digits of the
FP64-M2L error from $G=\OzGcellUfour$ at depth 4 and $G=\OzGcellUfive$ at depth 5 (FP64 errors $\OzFmmErrUfour$ and $\OzFmmErrUfive$),
clustered points from $G=\OzGcellCfour$ and $G=\OzGcellCfive$ ($\OzFmmErrCfour$ and $\OzFmmErrCfive$).
Requiring both depths gives
the uniform tier $G=\OzGstar$ and the clustered tier $G=\OzGstarCl$.
E131 recorded the $G=\OzGstarCl$ row of \cref{tab:ozaki}
without a criterion.

\par\medskip\noindent
\begin{minipage}{\columnwidth}
\makeatletter\def\@captype{table}\makeatother
\centering\small\setlength{\tabcolsep}{3.5pt}
\caption{$K=173$: DMMA time over each arm's time, one GH200 (E131). Error: relative Frobenius difference from
cuBLAS DGEMM on the same stacked product.
The displayed error column is for level 6.
Residue: medians of five rounds; GEMMul8: one process.}\label{tab:ozaki}
\begin{tabular}{lrrr}\toprule
arm & error & 262{,}144 & 32{,}768 \\\midrule
residue, $G=9$ & $\OzErrNine$ & \OzRsix & \OzRfive \\
residue, $G=11$ & $\OzErrEleven$ & \OzRsixEleven & \OzRfiveEleven \\
residue, $G=15$ & $\OzErrFifteen$ & \OzRsixFifteen & \OzRfiveFifteen \\
GEMMul8, $N=\OzGsNineN$ & $\OzGsNineErr$ & \OzDmmaOverGs & \OzDmmaOverGsFive \\
GEMMul8, $N=\OzGsFifteenN$ & $\OzGsFifteenErr$ & \OzGsFifteenOverDmma & \OzGsFifteenOverDmmaFive \\\bottomrule
\end{tabular}
\end{minipage}\par\medskip

We screened fast and accurate INT8 builds from upstream GEMMul8 6804813~\cite{gemmul8} with a patch confined to operator reuse in accurate mode.
Fast builds with $N=9,15$ won the two error-matched comparisons at both levels.
For one call per level, the operator was prepared once, and the measured library arm includes our FP64
im2col (\OzGsImMs\,ms).
At $G=9$ accuracy the GEMMul8 call alone took \OzGsGemmOverRi\x{} the time of our whole residue sum.
At DGEMM-level error, the stacked library took \OzGsFifteenOverRi\x{} our time at 262{,}144 boxes and
\OzGsFiveFifteenOverRi\x{} at 32{,}768. One call per operator was \OzPerCallOverRi\x{} slower than the residue kernel.
The factors in \cref{sec:ozaki} come from different processes.
Both implementations sum in residue space, and we did not profile
the library's phases, so the comparison leaves the source of the kernel's remaining gain unresolved.

\end{document}